\documentclass[12pt,letterpaper]{article}
\usepackage[margin=1in]{geometry}
\usepackage{setspace}
\usepackage{amsmath,amssymb,amsfonts,amsthm}

\usepackage{graphicx}
\usepackage{caption}
\usepackage{multirow,booktabs,array,tabularx}
\usepackage{placeins}
\usepackage{titling}
\usepackage{natbib}
\usepackage[colorlinks=true,citecolor=blue,linkcolor=black,urlcolor=blue]{hyperref}

\newcolumntype{C}{>{\centering \arraybackslash}X}
\newtheorem{theorem}{Theorem}
\newtheorem{assumption}{Assumption}
\newtheorem{lemma}{Lemma}

\begin{document}

\title{Estimation and Inference in Panel Models with Grouped Heterogeneity}
\author{Jinyong Hahn\thanks{%
Department of Economics, UCLA, Los Angeles, CA 90095, USA. Email:
hahn@econ.ucla.edu.} \\
UCLA \and Zhipeng Liao\thanks{%
Department of Economics, UCLA, Los Angeles, CA 90095, USA. Email:
zhipeng.liao@econ.ucla.edu.} \\
UCLA \and Konrad Menzel\thanks{%
Department of Economics, NYU, New York, NY 10012, USA. Email: km125@nyu.edu.}
\\
NYU \and Quang Vuong\thanks{%
Department of Economics, NYU, New York, NY 10012, USA. Email: qvuong@nyu.edu.%
} \\
NYU \and Wenyu Zhou\thanks{%
International Business School, Zhejiang University, Haining, Zhejiang
314400, China. Email: wenyuzhou@intl.zju.edu.cn.} \\
Zhejiang University}
\date{December 14, 2026}
\maketitle

\begin{abstract}
Grouped, time-varying heterogeneity offers a flexible alternative to
conventional panel fixed effects, but estimating many group-specific effects
complicates inference on common parameters. We develop a unified framework
for estimation and inference in linear and nonlinear panel models with known
individual and time groups. We derive an asymptotic expansion of the pooled
M-estimator that characterizes the leading incidental-parameter bias and
develop feasible analytical bias correction and heteroskedasticity and
autocorrelation robust inference procedures. Our theory accommodates
diverging numbers of individual and time groups, unbalanced group sizes,
including groups with bounded numbers of observations, nonstationary data,
and panels in which either dimension remains bounded. Simulations show
substantial improvements in estimation accuracy and confidence interval
coverage. An application to recession risk illustrates the empirical
relevance of allowing unobserved heterogeneity to evolve differently across
groups.

\bigskip

\noindent JEL Classification: C23, C13, C12\bigskip

\noindent \textit{Keywords: } Grouped heterogeneity; Incidental-parameter
bias; Robust inference
\end{abstract}

\section{Introduction\label{sec:intro}}

Unobserved heterogeneity poses a fundamental challenge in empirical economic
research. Unobserved characteristics of individuals, firms, and other
economic units may be correlated with explanatory variables, complicating
the estimation of economic relationships. Panel data provide valuable
information for addressing this challenge by following economic units over
time and allowing researchers to account for different forms of unobserved
heterogeneity. Conventional one-way and two-way fixed-effects models exploit
this information by controlling for time-invariant individual effects and
common time effects. These classical specifications impose important
restrictions: individual effects are assumed to remain constant over time,
while time effects are assumed to affect all individuals in the same way.
However, unobserved factors may instead be shared by groups of individuals
and evolve differently across groups over time. With the increasing
availability of large panel datasets, researchers have sought to accommodate
such flexible patterns of unobserved heterogeneity. Examples include %
\citet{CardHeiningKline2013}, \citet{SongEtAl2019}, and %
\citet{BloomDracaVanReenen2016}.

An emerging literature has developed methods for modeling and estimating
grouped heterogeneity in panel data. \citet{BonhommeManresa2015} made an
influential contribution to the literature by developing a framework that
allows individuals to share group-specific fixed effects that vary over
time. Subsequent research has developed methods for identifying latent group
structures and estimating heterogeneous panel models, including nonlinear
specifications; see, for example, \citet{su2016identifying} and %
\citet{bonhomme2022discretizing}.\footnote{\citet{BesterHansen2016} study
nonlinear panel models with time-invariant individual heterogeneity
approximated by observable group classifications, establishing conditions
under which both approximation and incidental-parameter biases are
asymptotically negligible.} Much of this literature focuses on identifying
latent group memberships or approximating continuous heterogeneity through
grouping. We instead study estimation and inference on common parameters
when the partitions of individuals and time periods are known. Even with
known partitions, numerous unrestricted group-specific effects can introduce
incidental-parameter bias. We derive an explicit asymptotic expansion and
develop feasible analytical bias correction and valid inference under $nT\to
\infty$, subject to conditions on the numbers and sizes of groups that allow
either panel dimension to remain bounded and group sample sizes to be highly
unequal.

We consider a broad class of nonlinear panel estimation problems involving a
common parameter $\theta$ and group-specific fixed effects $\gamma_{g,m}$,
where $g$ indexes groups in a partition of individuals and $m$ indexes
consecutive groups in a partition of time periods. The numbers of individual
and time groups may increase with the sample size. The common parameter is
estimated jointly with the group-specific effects by pooling observations
across individuals and time periods. This formulation accommodates a wide
range of fixed-effects structures, including conventional one-way fixed
effects, group-specific time paths, and piecewise time-varying individual
effects. Moreover, the framework applies to both linear and nonlinear panel
models, including logit and probit specifications.

The flexibility afforded by grouped heterogeneity introduces substantial
challenges for statistical inference. As the numbers of individual and time
groups increase, estimation of the associated nuisance parameters can have
non-negligible effects on the asymptotic distribution of the pooled
estimator of the common parameter. In classical one-way fixed-effects panel
data models, closely related complications are collectively known as the
incidental parameters problem and have been extensively studied in the
econometric literature; see, among others, \citet{NeymanScott1948}, %
\citet{HahnNewey2004}, and \citet{HahnKuersteiner2011}. %
\citet{FernandezValWeidner2016} extend analytical bias correction to
nonlinear panel models with additive individual and time fixed effects under
joint large-$n$, large-$T$ asymptotics. In the grouped setting studied here,
unequal group sample sizes can lead to nuisance-parameter estimators with
heterogeneous convergence rates. Moreover, groups with bounded sample sizes
fall outside asymptotic arguments that require every nuisance parameter to
be consistently estimated.

Our first main contribution is to establish a unified asymptotic theory for
pooled M-estimators with grouped heterogeneity under the general requirement
that $nT\rightarrow \infty$, without requiring both panel dimensions to
diverge or imposing a fixed limiting ratio between them. Subject to suitable
restrictions on the grouping structure, either $n$ or $T$ may remain bounded
as the other diverges, and the numbers of individual and time groups may
increase with the sample size. Group sample sizes may be highly unequal,
with some remaining bounded while others diverge. Under suitable growth
restrictions, bounded-size groups make an asymptotically negligible
aggregate contribution, so their nuisance parameters need not be
consistently estimated. To support future scalability and generalizability,
we developed a theory that accommodates misspecification of either the model
or the grouping structure, with the common pseudo-true parameter identified
by the pooled population criterion rather than each group-specific criterion
separately. We derive an asymptotic expansion separating the leading
orthogonalized score from the incidental-parameter bias and characterize the
asymptotic distribution using a finite-sample covariance normalization,
without requiring the normalized score covariance matrix to converge. To
accommodate unequal group sizes in feasible estimation, we regularize the
estimated second derivatives before inversion, allowing all groups to be
used without distinguishing between those with bounded and diverging sample
sizes.

Our asymptotic framework also accommodates nonstationarity over time. We
allow the distributions of observations to vary across individuals and time
periods, subject to weak dependence and moment conditions. This flexibility
is particularly important in dynamic models with time-varying group-specific
effects, as illustrated by Example 2 in Section \ref{sec: model} and the
dynamic probit model used in our simulations. Even when regressors and
disturbances are stationary, changes in group-specific effects generally
induce nonstationarity in individual outcome processes. When the
cross-sectional dimension diverges, asymptotic normality follows from a
central limit theorem based on cross-sectional independence without
requiring covariance stationarity over time. When the cross-sectional
dimension remains bounded and the time dimension diverges, asymptotic
normality follows from a central limit theorem for nonstationary strongly
mixing triangular arrays. Feasible covariance estimation requires
restrictions on certain score and derivative means, with mean-zero score
conditions relaxing some of these restrictions.

Building on this general asymptotic theory, we develop feasible procedures
for estimation and inference on the common parameters. We characterize the
leading incidental-parameter bias and construct an analytical estimator of
this bias. The bias estimator combines estimated derivatives with
group-level covariance estimates that account for temporal dependence. We
also develop a heteroskedasticity and autocorrelation consistent (HAC)
estimator of the covariance matrix of the orthogonalized score. The proposed
covariance estimators employ regularized centering and bandwidth choices
that accommodate both bounded and diverging time dimensions. We establish
that the bias estimation error is negligible at the $(nT)^{-1/2}$ scale and
that the resulting bias-corrected estimator is asymptotically normal under
feasible studentization. These results provide asymptotically valid standard
errors, confidence intervals, and tests of linear combinations of the common
parameters.

We investigate the finite-sample performance of the proposed methods through
Monte Carlo simulations based on three probit designs: a static model, a
dynamic model with state dependence, and a model with serially correlated
disturbances. The simulations cover large panels, panels with small cross
sections, and short panels, using unbalanced grouping structures that
include individual groups with only two individuals or time intervals with
only two periods. Across all three panel configurations, bias correction
substantially reduces estimation bias and root mean squared error while
bringing the coverage of nominal $95\%$ confidence intervals closer to the
nominal level. These improvements are especially pronounced under serial
dependence when one panel dimension is very small.

We further illustrate the empirical relevance of the framework through an
application to recession risk using quarterly data from six advanced
economies. We estimate a probit model relating the term spread and
short-term interest rates to subsequent recessions, allowing unobserved
heterogeneity to vary across countries and time groups. At the four-quarter
horizon, the bias-corrected term-spread coefficient is negative and
significant at the one percent level under all six grouping structures. In
contrast, the bias-corrected short-rate coefficients vary in sign and
magnitude across groupings, but all six are insignificant at the ten percent
level. Across eight forecasting horizons in the baseline specification, the
bias-corrected term-spread coefficient is negative throughout, with its
pointwise $95\%$ confidence interval including zero at one quarter but lying
entirely below zero at horizons of two through eight quarters. Although the
estimated bias corrections are relatively small, the application
demonstrates the flexibility of the proposed framework for estimation and
inference in nonlinear panels with small cross sections and long time
dimensions.

The remainder of the paper is organized as follows. Section~\ref{sec: model}
introduces the model and pooled M-estimator, with examples of grouped
heterogeneity. Section~\ref{sec:theory} develops the asymptotic theory,
characterizes the incidental-parameter bias, and establishes feasible
inference procedures. Section~\ref{sec:simulation} evaluates the
finite-sample performance of the proposed methods through Monte Carlo
simulations, while Section~\ref{sec:empirics} presents an empirical
application to recession risk. Section~\ref{sec:conclusion} concludes. The
Appendix provides the implementation algorithm and proofs of the main
theoretical results.

We adopt the following notation throughout the paper. The symbol $K$ denotes
a generic positive constant that may vary from line to line but does not
depend on the panel dimensions $n$ and $T$. A sum over an empty set is
defined to be zero. For any set $\mathcal{A}$, $|\mathcal{A}|$ denotes its
cardinality. We write $a\equiv b$ to indicate that $a$ is defined as $b$.
For real numbers $a_{1},\ldots,a_{J}$, let $(a_{j})_{j\leq
J}\equiv(a_{1},\ldots,a_{J})^{\top}$. For any matrix $A$, $A^{\top}$ denotes
its transpose, and $(A)_{i,j}$ denotes its $(i,j)$th element. The notation $%
\Vert A\Vert$ denotes the Euclidean norm for vectors and the Frobenius norm
for matrices, while $\Vert \cdot \Vert_{p}$ denotes the $L_{p}$-norm.

\section{Model and Estimation\label{sec: model}}

Consider the pooled quasi-log-likelihood criterion based on the observations 
$\{z_{i,t}\}_{i\leq n,t\leq T}$: 
\begin{equation}
\sum_{i\leq n}\sum_{t\leq T}\log f\left( z_{i,t};\theta ,\gamma
_{g(i),m(t)}\right) ,  \label{general_spec}
\end{equation}%
where $f(\cdot )$ is a known function, $\theta $ is a vector of unknown
parameters common to all individuals and time periods, and $\gamma
_{g(i),m(t)}$ is a fixed effect indexed by the group assignment functions $%
g(\cdot )$ and $m(\cdot )$. Their ranges are $\mathcal{G}\equiv \{1,\ldots
,G\}$ and $\mathcal{M}\equiv \{1,\ldots ,M\}$, respectively, and both
assignment functions are treated as known.

Let $\{I_{g}:g\in \mathcal{G}\}$ and $\{I_{m}:m\in \mathcal{M}\}$ denote the
partitions of $\{1,\ldots ,n\}$ and $\{1,\ldots ,T\}$ induced by $g(\cdot )$
and $m(\cdot )$, respectively. We assume that $m(\cdot )$ is nondecreasing,
so each $I_{m}$ is a consecutive time interval. Let $n_{g}$ and $T_{m}$
denote the sizes of $I_{g}$ and $I_{m}$, respectively, and write $\psi
(z_{i,t};\theta ,\gamma _{g,m})\equiv \log f(z_{i,t};\theta ,\gamma _{g,m})$%
. Let $\gamma _{\mathcal{G},m}\equiv (\gamma _{g,m}^{\top })_{g\in \mathcal{G%
}}^{\top }$ for $m\in \mathcal{M}$. We partition $\mathcal{G}\times \mathcal{%
M}=\mathcal{V}_{0}\cup \mathcal{V}_{1}$, where $\mathcal{V}_{0}\cap \mathcal{%
V}_{1}=\varnothing $. This partition accommodates unbalanced group
structures in which some groups have bounded sample sizes $n_{g}T_{m}$,
while others have diverging sample sizes. The corresponding growth
restrictions are specified in Assumption \ref{A5}.

Let $\Phi _{\theta }$ and $\Phi _{\gamma }$ be compact, convex subsets of $%
\mathbb{R}^{d_{\theta }}$ and $\mathbb{R}^{d_{\gamma }}$, respectively, and
define $\Phi \equiv \Phi _{\theta }\times \Phi _{\gamma }$. Let $\gamma _{%
\mathcal{V}_{1}}\equiv (\gamma _{g,m}^{\top })_{(g,m)\in \mathcal{V}%
_{1}}^{\top }$ and $\phi _{\mathcal{V}_{1}}\equiv (\theta ^{\top },\gamma _{%
\mathcal{V}_{1}}^{\top })^{\top }$, where the group-specific effects are
arranged in a fixed order of the indices $(g,m)\in \mathcal{V}_{1}$. Write $%
\Phi _{\mathcal{V}_{1}}\equiv \Phi _{\theta }\times \Phi _{\gamma }^{|%
\mathcal{V}_{1}|}$. We define the pseudo-true parameter vector by 
\begin{equation}
\phi _{\mathcal{V}_{1}}^{\ast }\equiv \underset{\phi _{\mathcal{V}_{1}}\in
\Phi _{\mathcal{V}_{1}}}{\arg \max }\sum_{(g,m)\in \mathcal{V}%
_{1}}(n_{g}T_{m})\Psi _{g,m}(\theta ,\gamma _{g,m}),  \label{true_para}
\end{equation}%
where 
\begin{equation}
\Psi _{g,m}(\theta ,\gamma _{g,m})\equiv (n_{g}T_{m})^{-1}\sum_{i\in
I_{g}}\sum_{t\in I_{m}}\mathbb{E}\left[ \psi (z_{i,t};\theta ,\gamma _{g,m})%
\right] .  \label{Psi_g_m}
\end{equation}%
Write $\phi _{\mathcal{V}_{1}}^{\ast }\equiv (\theta ^{\ast \top },\gamma _{%
\mathcal{V}_{1}}^{\ast \top })^{\top }$, where $\theta ^{\ast }$ is the
pseudo-true parameter common to all groups in $\mathcal{V}_{1}$, and $\gamma
_{\mathcal{V}_{1}}^{\ast }\equiv (\gamma _{g,m}^{\ast \top })_{(g,m)\in 
\mathcal{V}_{1}}^{\top }$ collects the group-specific pseudo-true effects.
We assume that $\phi _{g,m}^{\ast }\equiv (\theta ^{\ast \top },\gamma
_{g,m}^{\ast \top })^{\top }$ lies in the interior of $\Phi $ uniformly over 
$(g,m)\in \mathcal{V}_{1}$. This definition accommodates possible
misspecification of the model or grouping structure, since $\theta ^{\ast }$
need not maximize each group-specific population criterion separately.%
\footnote{%
Under Assumption \ref{A5}(i), groups in $\mathcal{V}_{0}$ have bounded
sample sizes and their aggregate contribution is asymptotically negligible.
Their group-specific effects need not be consistently estimable, even under
correct model specification, and are therefore excluded from the pseudo-true
parameter vector.}

We estimate $\theta ^{\ast }$ jointly with the group-specific effects using
the pooled M-estimator 
\begin{equation}
(\hat{{}\theta}^{\top },\hat{{}\gamma}_{\mathcal{G},1}^{\top },\ldots , \hat{
{}\gamma}_{\mathcal{G},M}^{\top })^{\top }\equiv \underset{\theta ,\{ \gamma
_{ \mathcal{G},m}\}_{m\in \mathcal{M}}}{\arg \max }\sum_{g\in \mathcal{G}
}\sum_{m\in \mathcal{M}} \sum_{i\in I_{g}}\sum_{t\in I_{m}} \psi
(z_{i,t};\theta ,\gamma _{g,m}).  \label{M_estimator}
\end{equation}%
The maximization is over parameter values satisfying $(\theta ^{\top
},\gamma _{g,m}^{\top })^{\top }\in \Phi$ for every $g$ and $m$.

Different choices of $g(\cdot )$ and $m(\cdot )$ accommodate a broad range
of fixed-effect structures. As $G$ and $M$ increase, the growing number of
nuisance parameters may induce incidental-parameter bias in estimating $%
\theta ^{\ast }$. Our framework characterizes this bias and develops
feasible inference procedures while allowing both $G$ and $M$ to diverge.
The following examples illustrate several such structures in empirical
research. The cited studies employ related, sometimes richer specifications
and may use different estimation methods. The first three examples use
linear panel models, while the fourth considers binary response models.

\bigskip

\noindent \textsc{Example 1 (Piecewise Time-Varying Individual Fixed
Effects).} In many empirical settings, an individual's unobserved
characteristics may evolve over time. Allowing individual effects to vary
across time intervals yields 
\begin{equation*}
y_{i,t}=x_{i,t}^\top \beta+\gamma_{i,m(t)}+\varepsilon_{i,t}.
\end{equation*}
Here $\theta=\beta$, $g(i)=i$, $G=n$, and $m(t)$ partitions the sample
period into $M$ consecutive intervals, within each of which the individual
effect remains constant. Related specifications are used to study changes in
the contributions of workers and firms to earnings inequality. For example, %
\citet{CardHeiningKline2013} estimate worker and establishment effects over
separate time intervals in Germany, while \citet{SongEtAl2019} examine the
evolution of worker and firm contributions to earnings inequality in the
United States. Other related applications study declining earnings
inequality in Brazil \citep{AlvarezEtAl2018} and labor supply to firms %
\citep{BassierDubeNaidu2022}. \hfill $\square $

\bigskip

\noindent \textsc{Example 2 (Group-Specific Time-Varying Fixed Effects).}
Individuals within the same group may be exposed to common unobserved
conditions that evolve over time. To accommodate such conditions in a
dynamic panel model, consider 
\begin{equation*}
y_{i,t}=\rho y_{i,t-1}+x_{i,t-1}^\top \beta
+\gamma_{g(i),t}+\varepsilon_{i,t},
\end{equation*}
where $\theta=(\rho,\beta^\top)^\top$, $m(t)=t$, and $M=T$. The effect $%
\gamma_{g,t}$ captures unobserved conditions shared by individuals in group $%
g$ that can vary freely over time. Using a related dynamic specification, %
\citet{BonhommeManresa2015} study the relationship between income and
democracy with group-specific time paths, in contrast to specifications with
additive country and time effects, such as \citet{AJRY2008}. Related static
applications examine globalization and nutrition %
\citep{OberlanderDisdierEtile2017} and abortion and mental health %
\citep{JanysSiflinger2024}. \hfill $\square$

\bigskip

\noindent \textsc{Example 3 (Group--Period Fixed Effects).} Unobserved
factors affecting the outcome may differ across groups and vary over time.
Such heterogeneity can be captured by a separate fixed effect for each
group--period combination: 
\begin{equation*}
y_{i,t}=x_{i,t}^\top \beta+\gamma_{g(i),m(t)}+\varepsilon_{i,t}.
\end{equation*}
Here $\theta=\beta$, and $g(i)$ may represent an individual's country,
industry, or state. The effect $\gamma_{g,m}$ captures unobserved factors
shared by individuals in group $g$ during interval $m$. In particular, $%
m(t)=t$ gives group--year fixed effects. Additive group and interval effects
correspond to the restriction $\gamma_{g,m}=\alpha_g+\lambda_m$, whereas the
estimator studied here allows the group--interval effects to vary freely.

With countries defining the groups, \citet{BloomDracaVanReenen2016} use
country--year effects to control for time-varying country-level shocks when
studying the effects of Chinese import competition on firm innovation.
Related applications use industry--year effects to study green-technology
hiring and patenting \citep{SautnerEtAl2023} and the employment effects of
exchange-rate shocks \citep{DaiXu2017}. \hfill $\square$

\bigskip

\noindent \textsc{Example 4 (Grouped Fixed Effects in Binary Response
Models).} Group--period fixed effects can also be incorporated into binary
response models. Consider the specification 
\begin{equation*}
\mathbb{P}(y_{i,t}=1\mid x_{i,t})=F(x_{i,t}^{\top }\beta +\gamma
_{g(i),m(t)}),
\end{equation*}%
where $F$ is a known cumulative distribution function (CDF), $\theta =\beta $%
, and the corresponding Bernoulli log-likelihood defines $\psi
(z_{i,t};\theta ,\gamma _{g,m})$. The specification yields a logit model
when $F$ is the logistic CDF, and a probit model when $F$ is the standard
normal CDF.

For example, \citet{MalmendierOppSaidi2016} use a conditional logit model
with industry--year effects to estimate propensity scores for matching
failed takeover targets to comparison firms. Related applications include
logit models with state--year effects for telephone firms' certification
decisions \citep{FanXiao2015} and probit models with industry--year effects
to study the relationship between investment experience and household stock
purchases \citep{Huang2019}. \hfill $\square $

\bigskip

These examples illustrate the flexibility of the framework in accommodating
grouped heterogeneity in linear and nonlinear panel models. The next section
establishes the asymptotic properties of the pooled M-estimator,
characterizes its incidental-parameter bias, and develops bias-corrected
inference.

\section{Asymptotic Theory\label{sec:theory}}

This section develops asymptotic theory for the pooled M-estimator $\hat{
{}\theta}$ and the associated inference procedures. Subsection \ref%
{subsec:asy_thoery} derives its asymptotic expansion and distribution,
including the leading incidental-parameter bias. Subsection \ref%
{subsec:bias_corr} develops a feasible estimator of this bias, while
Subsection \ref{subsec:inference} develops a consistent estimator of the
asymptotic variance and establishes the validity of bias-corrected inference.

\subsection{Asymptotic Distribution\label{subsec:asy_thoery}}

We study the pooled M-estimator in (\ref{M_estimator}) under an asymptotic
framework in which $n$, $T$, $G$, $M$, $n_{g}$, and $T_{m}$ are
nondecreasing sequences indexed by $l\rightarrow \infty $. We suppress their
dependence on $l$ for notational convenience. The following assumptions
provide sufficient conditions for the asymptotic results.

\begin{assumption}
\textit{\label{A1} (i)} For each $i$, $\{z_{i,t}\}_{t\geq 1}$ is a strong
mixing process; \textit{(ii)} the processes $\{z_{i,t}\}_{t\geq 1}$ are
independent across $i$; \textit{(iii)} $\sup_{i}|\alpha _{i}(j)|\leq Ka^{j}$
for some $a\in (0,1)$, where 
\begin{equation*}
\alpha _{i}(j)\equiv \sup_{t}\sup_{A\in \mathcal{A}_{t}^{i},\,B\in \mathcal{B%
}_{t+j}^{i}}\left \vert \mathbb{P}(A\cap B)-\mathbb{P}(A)\mathbb{P}(B)\right
\vert ,
\end{equation*}%
and $\mathcal{A}_{t}^{i}$ and $\mathcal{B}_{t}^{i}$ denote the sigma-fields
generated by $\{z_{i,s}\}_{s\leq t}$ and $\{z_{i,s}\}_{s\geq t}$,
respectively.
\end{assumption}

Assumption \ref{A1} imposes cross-sectional independence and strong mixing
over time with a uniform geometric decay rate, as commonly assumed in the
nonlinear fixed-effects literature; see, for example, %
\citet{HahnKuersteiner2002}, \citet{HahnNewey2004}, and %
\citet{HahnKuersteiner2011}. Unlike \citet{HahnKuersteiner2011}, we do not
require stationarity of $z_{i,t}$ for any given $i$, allowing its
distribution to vary across individuals and time periods. This flexibility
is particularly relevant to dynamic models with time-varying group-specific
effects, as illustrated by Example 2.

\begin{assumption}
\textit{\label{A2} For each }$\eta >0$\textit{, there exists } $c_{\eta }>0$%
\textit{\ such that} 
\begin{equation*}
\sum_{(g,m)\in \mathcal{V}_{1}}(n_{g}T_{m})\Psi _{g,m}(\theta ^{\ast
},\gamma _{g,m}^{\ast })-\sup_{\{ \theta \in \Phi _{\theta }:\,||\theta
-\theta ^{\ast }||>\eta \}}\sum_{(g,m)\in \mathcal{V}_{1}}(n_{g}T_{m})\sup_{%
\gamma \in \Phi _{\gamma }}\Psi _{g,m}(\theta ,\gamma )\geq c_{\eta }(nT)
\end{equation*}%
\textit{and} 
\begin{equation*}
\inf_{(g,m)\in \mathcal{V}_{1}}\left \{ \Psi _{g,m}(\theta ^{\ast },\gamma
_{g,m}^{\ast })-\sup_{\{ \gamma \in \Phi _{\gamma }:\,||\gamma -\gamma
_{g,m}^{\ast }||>\eta \}}\Psi _{g,m}(\theta ^{\ast },\gamma )\right \} \geq
c_{\eta }.
\end{equation*}
\end{assumption}

Assumption \ref{A2} imposes uniform identification of the common parameter
and the group-specific effects associated with $\mathcal{V}_{1}$. The first
condition requires the pooled population criterion, after maximizing over
the group-specific effects and normalizing by $nT$, to remain uniformly
separated from its maximum outside any neighborhood of $\theta ^{\ast }$.
The second condition requires uniform identification of the group-specific
effects over $\mathcal{V}_{1}$ conditional on $\theta ^{\ast }$. No
identification condition is imposed on the group-specific effects associated
with $\mathcal{V}_{0}$, whose sample sizes remain bounded.

Assumption \ref{A2} allows for misspecification of the grouping structure.
When the model and grouping structure are correctly specified, one may
instead impose the stronger groupwise identification condition: for each $%
\eta >0$, there exists $c_{\eta }>0$ such that 
\begin{equation}
\min_{(g,m)\in \mathcal{V}_{1}}\left[ \Psi _{g,m}(\theta ^{\ast },\gamma
_{g,m}^{\ast })-\sup_{\{ \phi _{g,m}\in \Phi :\, \Vert \phi _{g,m}-\phi
_{g,m}^{\ast }\Vert >\eta \}}\Psi _{g,m}(\theta ,\gamma _{g,m})\right] \geq
c_{\eta },  \label{ID_True}
\end{equation}%
where $\phi _{g,m}\equiv (\theta ^{\top },\gamma _{g,m}^{\top })^{\top }$.
Together with Assumption \ref{A5}(i) below, this condition implies
Assumption \ref{A2} for all sufficiently large $nT$. Under grouping
misspecification, however, the group-specific population criteria, after
maximizing over their respective group-specific effects, may have different
maximizers for the common parameter. Thus, (\ref{ID_True}) may fail even
when Assumption \ref{A2} holds.

\begin{assumption}
\textit{\label{A3}} Let $\psi (z_{i,t};\phi )$ be a function indexed by a
parameter vector $\phi =(\phi _{j})_{j\leq k}\in \Phi $, where $k\equiv \dim
(\phi )$ is fixed and $\Phi \equiv \Phi _{\theta }\times \Phi _{\gamma }$ is
a compact, convex subset of $\mathbb{R}^{k}$. For a multi-index $\nu =(\nu
_{1},\ldots ,\nu _{k})^{\top }$ of nonnegative integers, let $|\nu |\equiv
\sum_{j=1}^{k}\nu _{j}$ and $D^{\nu }\psi (z_{i,t};\phi )\equiv \partial
^{|\nu |}\psi (z_{i,t};\phi )/\partial \phi _{1}^{\nu _{1}}\cdots \partial
\phi _{k}^{\nu _{k}}$. Then: \textit{(i)} there exists a function $%
M(z_{i,t}) $ such that 
\begin{equation*}
\left \vert D^{\nu }\psi (z_{i,t};\phi _{1})-D^{\nu }\psi (z_{i,t};\phi
_{2})\right \vert \leq M(z_{i,t})\Vert \phi _{1}-\phi _{2}\Vert ,
\end{equation*}%
for all $\phi _{1},\phi _{2}\in \Phi $ and $|\nu |\leq 4$; \textit{(ii)} $%
\sup_{i,t}\mathbb{E}[|M(z_{i,t})|^{p+\delta }]<K$ for some integer $p>\max
\{4,k+\delta \}$ and some $\delta >0$; \textit{(iii) }for some fixed $\phi
_{0}\in \Phi $, $\sup_{i,t}\mathbb{E}[|D^{\nu }\psi (z_{i,t};\phi
_{0})|^{p+\delta }]<K$ for every multi-index $\nu $ with $|\nu |\leq 4$.
\end{assumption}

Assumption \ref{A3} imposes compactness, smoothness, and moment conditions
similar to those in the nonlinear fixed-effects literature; see, for
example, \citet{HahnNewey2004} and \citet{HahnKuersteiner2011}. These
conditions establish uniform laws of large numbers and justify higher-order
expansions of the first-order conditions. Compactness and the Lipschitz
condition extend the moment bounds at $\phi _{0}$ uniformly over $\Phi $ and
all observations. The required orders of smoothness and moments allow us to
control higher-order remainders and maxima over a growing number of groups
when $G$ and $M$ diverge.

For any $(g,m)\in \mathcal{V}_{1}$,\ define\ $\hat{\Psi}_{ab,g,m}\equiv
(n_{g}T_{m})^{-1}\sum_{i\in I_{g}}\sum_{t\in I_{m}}\psi _{ab}(z_{i,t};\phi
_{g,m}^{\ast })$ and $\Psi _{ab,g,m}\equiv \mathbb{E}[\hat{\Psi}_{ab,g,m}]$\
for $a,b\in \{ \gamma ,\theta \}$, where $\psi _{ab}(z_{i,t};\phi )\equiv
\partial ^{2}\psi (z_{i,t};\phi )/(\partial a\, \partial b^{\top })$.

\begin{assumption}
\textit{\label{A4} }The smallest eigenvalue of $H_{\theta \theta }$ is
bounded below by $K^{-1}$, where $H_{\theta \theta }\equiv
(nT)^{-1}\sum_{(g,m)\in \mathcal{V}_{1}}(n_{g}T_{m})\left( \Psi _{\theta
\gamma ,g,m}\Psi _{\gamma \gamma ,g,m}^{-1}\Psi _{\gamma \theta ,g,m}-\Psi
_{\theta \theta ,g,m}\right) $. In addition, the smallest eigenvalues of $%
-\Psi _{\gamma \gamma ,g,m}$ are bounded below by $K^{-1}$ uniformly over $%
(g,m)\in \mathcal{V}_{1}$.
\end{assumption}

Assumption \ref{A4} imposes local identification conditions for the common
parameter $\theta $ and the group-specific effects $\gamma _{g,m}$.
Specifically, it requires the population Hessian for the common parameter,
after concentrating out the group-specific effects over $\mathcal{V}_{1}$,
to be negative definite, and the population criteria to have uniformly
negative curvature in the group-specific effects across all groups in $%
\mathcal{V}_{1}$. These restrictions are analogous to those in the nonlinear
fixed-effects literature. We next impose growth restrictions on groups in $%
\mathcal{V}_{0}$ and $\mathcal{V}_{1}$.

\begin{assumption}
\textit{\label{A5} (i)} $|\mathcal{V}_{1}|^{2/p}\max_{(g,m)\in \mathcal{V}
_{1}}(n_{g}T_{m})^{-1/2}=o(1)$ with $\mathcal{V}_{1}\neq \varnothing $, $%
\max_{(g,m)\in \mathcal{V}_{0}}n_{g}T_{m}\leq K$ and $|\mathcal{V}
_{0}|(nT)^{-1/2}=o(1)$; \textit{(ii)} $GM=O((nT)^{1/2})$.
\end{assumption}

Assumption \ref{A5} controls the effects of estimating $GM$ group-specific
nuisance parameters on the estimation of the common parameter. Part (i)
allows groups with bounded sample sizes, provided their aggregate
contribution is negligible at the $(nT)^{-1/2}$ scale. It also requires the
sample sizes of groups in $\mathcal{V}_{1}$ to grow sufficiently rapidly
relative to their number and the available moment order, ensuring uniform
consistency of their nuisance-parameter estimators. Part (ii) restricts the
number of group-specific effects so that the aggregate incidental-parameter
bias is at most of the same order as the leading stochastic term. Together,
these conditions accommodate unbalanced groups while allowing both $G$ and $%
M $ to diverge. They hold automatically when $G$ and $M$ are fixed and $%
n_{g} $ and $T_{m}$ are proportional to $n$ and $T$, respectively, with $%
nT\rightarrow \infty $. When $\mathcal{V}_{0}$ is empty, the corresponding
restrictions are understood to be vacuous.

We next establish an asymptotic expansion of the pooled M-estimator $\hat{%
{}\theta}$.\ For any $(g,m)\in \mathcal{V}_{1}$ and $a\in \{ \theta ,\gamma \}$%
, let 
\begin{equation*}
\hat{\Psi}_{a,g,m}\equiv (n_{g}T_{m})^{-1}\sum_{i\in I_{g}}\sum_{t\in
I_{m}}\psi _{a}(z_{i,t}),\qquad \psi _{a}(z_{i,t})\equiv \frac{\partial \psi
(z_{i,t};\phi _{g,m}^{\ast })}{\partial a},
\end{equation*}%
write\ $\Psi _{a,g,m}\equiv \mathbb{E}[\hat{\Psi}_{a,g,m}]$, and define 
\begin{equation*}
\Psi _{a_{j}\gamma \gamma ,g,m}\equiv (n_{g}T_{m})^{-1}\sum_{i\in
I_{g}}\sum_{t\in I_{m}}\mathbb{E}\left[ \frac{\partial ^{2}}{\partial \gamma
\, \partial \gamma ^{\top }}\left( \frac{\partial \psi (z_{i,t};\phi
_{g,m}^{\ast })}{\partial a_{j}}\right) \right] ,
\end{equation*}%
for $j=1,\ldots ,d_{a}$, where $d_{a}$ denotes the dimension of $a$. The
following theorem characterizes the leading stochastic component and the
incidental-parameter bias of $\hat{{}\theta}$.

\begin{theorem}
\label{Rep_Theta} Under Assumptions \ref{A1}, \ref{A2}, \ref{A3}, \ref{A4},
and \ref{A5}, we have 
\begin{eqnarray}
\hat{{}\theta}-\theta ^{\ast } &=&H_{\theta \theta
}^{-1}(nT)^{-1}\sum_{(g,m)\in \mathcal{V}_{1}}(n_{g}T_{m})(\hat{\Psi}%
_{\theta ,g,m}-\Psi _{\theta \gamma ,g,m}\Psi _{\gamma \gamma ,g,m}^{-1}\hat{%
\Psi}_{\gamma ,g,m})  \notag \\
&&\quad +H_{\theta \theta }^{-1}(nT)^{-1}\sum_{(g,m)\in \mathcal{V}%
_{1}}(n_{g}T_{m})B_{\theta ,g,m}+o_{p}((nT)^{-1/2}),  \label{Theta_Exp}
\end{eqnarray}%
where $H_{\theta \theta }$ is defined in Assumption \ref{A4}, and 
\begin{eqnarray*}
B_{\theta ,g,m} &\equiv &-\mathbb{E}[(\hat{\Psi}_{\theta \gamma ,g,m}-\Psi
_{\theta \gamma ,g,m}\Psi _{\gamma \gamma ,g,m}^{-1}\hat{\Psi}_{\gamma
\gamma ,g,m})\Psi _{\gamma \gamma ,g,m}^{-1}\hat{\Psi}_{\gamma ,g,m}] \\
&&\quad -2^{-1}\Psi _{\theta \gamma ,g,m}\Psi _{\gamma \gamma ,g,m}^{-1}%
\mathbb{E}[(\hat{\Psi}_{\gamma ,g,m}^{\top }\Psi _{\gamma \gamma
,g,m}^{-1}\Psi _{\gamma _{j}\gamma \gamma ,g,m}\Psi _{\gamma \gamma
,g,m}^{-1}\hat{\Psi}_{\gamma ,g,m})_{j\leq d_{\gamma }}] \\
&&\quad +2^{-1}\mathbb{E}[(\hat{\Psi}_{\gamma ,g,m}^{\top }\Psi _{\gamma
\gamma ,g,m}^{-1}\Psi _{\theta _{j}\gamma \gamma ,g,m}\Psi _{\gamma \gamma
,g,m}^{-1}\hat{\Psi}_{\gamma ,g,m})_{j\leq d_{\theta }}].
\end{eqnarray*}
\end{theorem}

Theorem \ref{Rep_Theta} decomposes the estimation error of $\hat{{}\theta}$
into a leading stochastic component and an incidental-parameter bias. The
first term in (\ref{Theta_Exp}) is a weighted sum of the scores for $\theta$%
, orthogonalized with respect to the nuisance-parameter scores. The
population first-order conditions imply that this term has mean zero, and
its covariance determines the leading variance of $\hat{{}\theta}$. The second
term captures the leading incidental-parameter bias, with $B_{\theta,g,m}$
representing the second-order contribution of each group.

We next derive the asymptotic distribution of $\hat{{}\theta}$. For $i\in
I_{g} $ and $t\in I_{m}$ with $(g,m)\in \mathcal{V}_{1}$, define 
\begin{equation*}
U_{i,t}\equiv \psi _{\theta }(z_{i,t})-\Psi _{\theta \gamma ,g,m}\Psi
_{\gamma \gamma ,g,m}^{-1}\psi _{\gamma }(z_{i,t}).
\end{equation*}%
For $i\in I_{g}$ and $t\in I_{m}$ with $(g,m)\in \mathcal{V}_{0}$, let $%
U_{i,t}=0$. Therefore, 
\begin{equation}
(nT)^{-1/2}\sum_{(g,m)\in \mathcal{V}_{1}}(n_{g}T_{m})(\hat{\Psi}_{\theta
,g,m}-\Psi _{\theta \gamma ,g,m}\Psi _{\gamma \gamma ,g,m}^{-1}\hat{\Psi}%
_{\gamma ,g,m})=(nT)^{-1/2}\sum_{i\leq n}\sum_{t\leq T}U_{i,t}.
\label{Def_U_it}
\end{equation}%
By Assumption \ref{A1}(ii), 
\begin{equation*}
\Omega _{u,n,T}\equiv \mathrm{Var}\left( (nT)^{-1/2}\sum_{i\leq
n}\sum_{t\leq T}U_{i,t}\right) =\mathrm{Var}\left( n^{-1/2}\sum_{i\leq
n}S_{i,T}\right) =n^{-1}\sum_{i\leq n}\Omega _{u,i,T},
\end{equation*}%
where $S_{i,T}\equiv T^{-1/2}\sum_{t\leq T}U_{i,t}$ and $\Omega
_{u,i,T}\equiv \mathrm{Var}(S_{i,T})$. The population first-order conditions
imply that $\sum_{(g,m)\in \mathcal{V}_{1}}(n_{g}T_{m})\Psi _{\theta ,g,m}=0$
and $\Psi _{\gamma ,g,m}=0$ for every $(g,m)\in \mathcal{V}_{1}$.
Consequently, $\sum_{i\leq n}\sum_{t\leq T}\mathbb{E}[U_{i,t}]=0$. The
following assumption ensures that $\Omega _{u,n,T}$ is nondegenerate.

\begin{assumption}
\label{A6} The smallest eigenvalue of $\Omega_{u,n,T}$ is uniformly bounded
away from zero.
\end{assumption}

Under Assumptions \ref{A1}--\ref{A6}, asymptotic normality can be
established without stationarity restrictions. When $n$ diverges,
cross-sectional independence permits a triangular-array central limit
theorem across individuals, with temporal dependence incorporated into $%
S_{i,T}$. When $n$ remains bounded and $T$ diverges, the central limit
theorem for nonstationary strongly mixing triangular arrays of %
\citet{ekstrom2014general} applies. Neither case requires stationarity or
additional restrictions on the relative growth rates of $n$ and $T$ beyond
the stated assumptions.

\begin{theorem}
\label{Asy_Dnt_Theta} Under Assumptions \ref{A1}, \ref{A2}, \ref{A3}, \ref%
{A4}, \ref{A5}, and \ref{A6}, we have 
\begin{equation}
(H_{\theta \theta }^{-1}\Omega _{u,n,T}H_{\theta \theta
}^{-1})^{-1/2}(nT)^{1/2}(\hat{{}\theta}-\theta ^{\ast }-B_{\theta
})\rightarrow _{d}N(0,I_{d_{\theta }}),  \label{Asy_Dnt_Theta_1}
\end{equation}
where $B_{\theta }\equiv H_{\theta \theta }^{-1}(nT)^{-1}\sum_{(g,m)\in 
\mathcal{V}_{1}}(n_{g}T_{m})B_{\theta ,g,m}$.
\end{theorem}

Theorem \ref{Asy_Dnt_Theta} establishes asymptotic normality of $\hat{{}\theta}
$ after accounting for the incidental-parameter bias $B_{\theta}$. Under the
stated assumptions, the leading bias is at most of order $(nT)^{-1/2}$ and
may therefore affect the limiting distribution. Bias correction is
unnecessary when $B_{\theta}=o((nT)^{-1/2})$. The leading covariance matrix
of $\hat{{}\theta}$ is $(nT)^{-1}H_{\theta \theta}^{-1}
\Omega_{u,n,T}H_{\theta \theta}^{-1}$, where the finite-sample covariance
matrix $\Omega_{u,n,T}$ is used without requiring convergence to a fixed
limiting matrix. The result accommodates heterogeneity across individuals
and groups and, subject to the stated restrictions on the grouping
structure, allows either $n$ or $T$ to remain bounded while the other
diverges, as well as joint divergence of both dimensions.

For feasible inference, we estimate $H_{\theta \theta }$ by its sample
analogue and construct consistent estimators of $B_{\theta }$ and $\Omega
_{u,n,T}$. Estimation of the latter two quantities must account for temporal
dependence, as both involve second moments of time-series partial sums. The
next two subsections develop these estimators and establish the validity of
bias-corrected, studentized inference on $\theta ^{\ast }$.

\subsection{Bias Correction \label{subsec:bias_corr}}

In this subsection, we construct a feasible estimator of the leading
incidental-parameter bias in Theorem \ref{Rep_Theta}. For the feasible
procedures in this and the next subsection, we focus on scalar
group-specific effects $\gamma _{g,m}$, as in the examples of Section \ref%
{sec: model}. The vector-valued case can be treated analogously using the
corresponding matrix and higher-order derivative expressions.

For scalar $\gamma _{g,m}$, the group-specific bias in Theorem \ref%
{Rep_Theta} reduces to 
\begin{equation}
B_{\theta ,g,m}=A_{g,m}\mathbb{E}[\hat{\Psi}_{\gamma ,g,m}^{2}]-\Psi
_{\gamma \gamma ,g,m}^{-1}\mathbb{E}\left[ \left( \hat{\Psi}_{\theta \gamma
,g,m}-\frac{\Psi _{\theta \gamma ,g,m}}{\Psi _{\gamma \gamma ,g,m}}\hat{\Psi}%
_{\gamma \gamma ,g,m}\right) \hat{\Psi}_{\gamma ,g,m}\right] ,
\label{Bias_0}
\end{equation}%
where 
\begin{equation*}
A_{g,m}\equiv (2\Psi _{\gamma \gamma ,g,m}^{2})^{-1}(\Psi _{\theta \gamma
\gamma ,g,m}-\Psi _{\gamma \gamma ,g,m}^{-1}\Psi _{\theta \gamma ,g,m}\Psi
_{\gamma \gamma \gamma ,g,m}).
\end{equation*}%
We estimate the population derivatives by their sample analogues. For $%
a,b\in \{ \theta ,\gamma \}$, define 
\begin{eqnarray}
\tilde{\Psi}_{ab,g,m} &\equiv &(n_{g}T_{m})^{-1}\sum_{i\in I_{g}}\sum_{t\in
I_{m}}\psi _{ab}(z_{i,t};\hat{{}\phi}_{g,m}),  \label{2nd_Derv_Est} \\
\tilde{\Psi}_{a\gamma \gamma ,g,m} &\equiv &(n_{g}T_{m})^{-1}\sum_{i\in
I_{g}}\sum_{t\in I_{m}}\frac{\partial ^{2}}{\partial \gamma ^{2}}\left( 
\frac{\partial \psi (z_{i,t};\hat{{}\phi}_{g,m})}{\partial a}\right) .
\label{3rd_Derv_Est}
\end{eqnarray}%
Here $\hat{{}\phi}_{g,m}\equiv (\hat{{}\theta}^{\top },\hat{{}\gamma}_{g,m}^{\top
})^{\top }$. These estimators yield 
\begin{equation}
\hat{A}_{g,m}\equiv (2\bar{\Psi}_{\gamma \gamma ,g,m}^{2})^{-1}(\tilde{\Psi}%
_{\theta \gamma \gamma ,g,m}-\bar{\Psi}_{\gamma \gamma ,g,m}^{-1}\tilde{\Psi}%
_{\theta \gamma ,g,m}\tilde{\Psi}_{\gamma \gamma \gamma ,g,m}),
\label{A_gm_Est}
\end{equation}%
where%
\begin{equation*}
\bar{\Psi}_{\gamma \gamma ,g,m}\equiv -|\tilde{\Psi}_{\gamma \gamma
,g,m}|-(n_{g}T_{m})^{-2}.
\end{equation*}%
We estimate the Hessian matrix $H_{\theta \theta }$ by 
\begin{equation}
\hat{H}_{\theta \theta }\equiv -(nT)^{-1}\sum_{g\in \mathcal{G}}\sum_{m\in 
\mathcal{M}}(n_{g}T_{m})(\tilde{\Psi}_{\theta \theta ,g,m}-\tilde{\Psi}%
_{\theta \gamma ,g,m}\bar{\Psi}_{\gamma \gamma ,g,m}^{-1}\tilde{\Psi}%
_{\gamma \theta ,g,m}).  \label{Hessian_Est}
\end{equation}

The regularized derivative estimator $\bar{\Psi}_{\gamma \gamma,g,m}$
ensures stable inversion, particularly for groups in $\mathcal{V}_{0}$,
where derivative estimators need not be consistent. By construction, 
\begin{equation*}
-\bar{\Psi}_{\gamma \gamma ,g,m}\geq (n_{g}T_{m})^{-2},\qquad |\bar{\Psi}
_{\gamma \gamma ,g,m}^{-1}|\leq (n_{g}T_{m})^{2}.
\end{equation*}%
Since $n_gT_m$ is uniformly bounded over $\mathcal{V}_{0}$, the regularized
inverse remains bounded, and Assumptions \ref{A3} and \ref{A5}(i) imply that
these groups contribute $O_p(|\mathcal{V}_{0}|(nT)^{-1})=o_p((nT)^{-1/2})$
to $\hat{H}_{\theta \theta}$. For groups in $\mathcal{V}_{1}$, uniform
consistency of the derivative estimators and Assumptions \ref{A4} and \ref%
{A5}(i) ensure that $\bar{\Psi}_{\gamma \gamma,g,m}= \tilde{\Psi}_{\gamma
\gamma,g,m}-(n_gT_m)^{-2}$ with probability approaching one, so the
regularization term is asymptotically negligible. Thus, $\hat{H}_{\theta
\theta}$ can be computed using all groups without distinguishing between $%
\mathcal{V}_{0}$ and $\mathcal{V}_{1}$ in practice.

The two expectations in (\ref{Bias_0}) involve second moments of time-series
sums and must generally account for serial dependence. The population
first-order condition for $\gamma $ implies that $\sum_{i\in
I_{g}}\sum_{t\in I_{m}}\psi _{\gamma }(z_{i,t})$ has mean zero for any $%
(g,m)\in \mathcal{V}_{1}$, so 
\begin{equation*}
\hat{\Psi}_{\gamma ,g,m}=(n_{g}T_{m})^{-1}\sum_{i\in I_{g}}\sum_{t\in
I_{m}}\psi _{\gamma }(z_{i,t})=(n_{g}T_{m})^{-1}\sum_{i\in I_{g}}\sum_{t\in
I_{m}}\psi _{\gamma }^{\ast }(z_{i,t}),
\end{equation*}%
where $\psi _{\gamma }^{\ast }(z_{i,t})\equiv \psi _{\gamma }(z_{i,t})-%
\mathbb{E}[\psi _{\gamma }(z_{i,t})]$. By Assumption \ref{A1}(ii), 
\begin{equation}
\mathbb{E}[\hat{\Psi}_{\gamma ,g,m}^{2}]=n_{g}^{-2}\sum_{i\in I_{g}}\mathbb{E%
}\left[ \left( T_{m}^{-1}\sum_{t\in I_{m}}\psi _{\gamma }^{\ast
}(z_{i,t})\right) ^{2}\right] =(n_{g}T_{m})^{-1}\Omega _{\gamma ,g,m},
\label{Bias_1}
\end{equation}%
where 
\begin{equation*}
\Omega _{\gamma ,g,m}\equiv n_{g}^{-1}\sum_{i\in I_{g}}\Omega _{\gamma
,i,T_{m}},\qquad \Omega _{\gamma ,i,T_{m}}\equiv \mathrm{Var}\left(
T_{m}^{-1/2}\sum_{t\in I_{m}}\psi _{\gamma }(z_{i,t})\right) .
\end{equation*}

To express the second expectation in (\ref{Bias_0}), for $i\in I_{g}$ and $%
t\in I_{m}$ with $(g,m)\in \mathcal{V}_{1}$, define 
\begin{equation*}
v_{i,t}\equiv \psi _{\theta \gamma }(z_{i,t})-\Psi _{\gamma \gamma
,g,m}^{-1}\Psi _{\theta \gamma ,g,m}\psi _{\gamma \gamma }(z_{i,t}),
\end{equation*}%
where $\psi _{ab}(z_{i,t})\equiv \partial ^{2}\psi (z_{i,t};\phi
_{g,m}^{\ast })/\partial a\partial b^{\top }$ for $a,b\in \{ \theta ,\gamma \}
$. Assumption \ref{A1}(ii) and the population first-order condition yield 
\begin{equation}
\mathbb{E}[(\Psi _{\gamma \gamma ,g,m}^{-1}\hat{\Psi}_{\theta \gamma
,g,m}-\Psi _{\gamma \gamma ,g,m}^{-2}\Psi _{\theta \gamma ,g,m}\hat{\Psi}%
_{\gamma \gamma ,g,m})\hat{\Psi}_{\gamma ,g,m}]=(n_{g}T_{m})^{-1}\Psi
_{\gamma \gamma ,g,m}^{-1}\Omega _{v,g,m},  \label{Bias_2}
\end{equation}%
where 
\begin{equation*}
\Omega _{v,g,m}\equiv n_{g}^{-1}\sum_{i\in I_{g}}\Omega _{v,i,T_{m}},\qquad
\Omega _{v,i,T_{m}}\equiv \mathrm{Cov}\left( T_{m}^{-1/2}\sum_{t\in
I_{m}}v_{i,t},T_{m}^{-1/2}\sum_{t\in I_{m}}\psi _{\gamma }(z_{i,t})\right) .
\end{equation*}%
Combining (\ref{Bias_0}), (\ref{Bias_1}) and (\ref{Bias_2}) gives 
\begin{equation}
B_{\theta }=H_{\theta \theta }^{-1}(nT)^{-1}\sum_{(g,m)\in \mathcal{V}%
_{1}}\left( A_{g,m}\Omega _{\gamma ,g,m}-\Psi _{\gamma \gamma
,g,m}^{-1}\Omega _{v,g,m}\right) .  \label{Bias_3}
\end{equation}%
We estimate the two covariance quantities in (\ref{Bias_3}) using
Bartlett-kernel HAC estimators under the following assumption.

\begin{assumption}
\label{A7} (i) Either $\mathbb{E}[\psi _{\gamma }(z_{i,t})]=0$ for every $%
i\in I_{g}$, $t\in I_{m}$, and $(g,m)\in \mathcal{V}_{1}$, or $\mathbb{E}%
[\psi _{\gamma }(z_{i,t})]$, $\mathbb{E}[\psi _{\theta \gamma }(z_{i,t})]$,
and $\mathbb{E}[\psi _{\gamma \gamma }(z_{i,t})]$ are constant across $t\in
I_{m}$ for every $i\in I_{g}$ and $(g,m)\in \mathcal{V}_{1}$; (ii) one of
the following conditions holds: (a) $\max_{(g,m)\in \mathcal{V}_{1}}(\log
(2n_{g}))^{2}T_{m}^{-1}=o(1)$; or (b) $\mathbb{E}[\psi _{\gamma
}(z_{i,t})]=0 $ for every $i\in I_{g}$, $t\in I_{m}$, and $(g,m)\in \mathcal{%
V}_{1}$.
\end{assumption}

For groups in $\mathcal{V}_{1}$, Assumption \ref{A7}(i) requires either that
the nuisance score has mean zero for every individual and time, or that the
means of the nuisance score and second derivatives entering $v_{i,t}$ are
constant within each time interval. The first alternative allows the second
derivative means to vary over time, while neither alternative requires
stationarity. Assumption \ref{A7}(ii) controls the effects of regularized
centering. Condition (a) requires diverging time-interval lengths in $%
\mathcal{V}_{1}$, subject to restrictions relative to individual-group
sizes, while condition (b) permits bounded time intervals when the nuisance
score has mean zero for every individual and time in these groups.

For any $m\in \mathcal{M}$, let $\mathcal{T}_{j,m}\equiv \{t\in I_{m}:t+j\in
I_{m}\}$. To construct the bias estimator, define 
\begin{equation*}
\tilde{\Gamma}_{\gamma ,i,m}(j)\equiv (T_{m}-|j|)^{-1}\sum_{t\in \mathcal{T}%
_{j,m}}(\hat{{}\psi}_{\gamma }(z_{i,t})-\tilde{{}\psi}_{\gamma ,i,m})(\hat{{}\psi}%
_{\gamma }(z_{i,t+j})-\tilde{{}\psi}_{\gamma ,i,m})
\end{equation*}%
for $|j|\leq T_{m}-1$, where 
\begin{equation*}
\tilde{{}\psi}_{\gamma ,i,m}\equiv (T_{m}+\log (2n_{g}))^{-1}\sum_{t\in I_{m}}%
\hat{{}\psi}_{\gamma }(z_{i,t}),\  \  \  \hat{{}\psi}_{\gamma }(z_{i,t})\equiv \psi
_{\gamma }(z_{i,t};\hat{{}\phi}_{g,m}).
\end{equation*}%
For each $g$ and $m$, we construct a Bartlett-kernel HAC estimator%
\begin{equation}
\tilde{\Omega}_{\gamma ,i,k_{g,m}}\equiv \sum_{|j|\leq k_{g,m}}\left( 1-%
\frac{|j|}{k_{g,m}+1}\right) \tilde{\Gamma}_{\gamma ,i,m}(j),  \label{HACE_1}
\end{equation}%
with bandwidth $k_{g,m}\equiv \min \{T_{m}-1,\lfloor T_{m}^{1/4}(\log
(2n_{g}))^{1/2}\rfloor \}$.

The regularized centering and bandwidth accommodate both bounded and
diverging time-interval lengths. Under Assumption \ref{A7}(ii)(a), $\log
(2n_{g})T_{m}^{-1}=o(1)$ uniformly over $\mathcal{V}_{1}$, making
regularized centering asymptotically equivalent to ordinary sample-mean
centering. Under part (b), when $T_{m}$ is bounded and $n_{g}$ diverges, $%
\tilde{{}\psi}_{\gamma ,i,m}$ converges to zero and $k_{g,m}$ eventually
equals $T_{m}-1$. The resulting Bartlett weights match those in $\Omega
_{\gamma ,i,T_{m}}$, while cross-sectional averaging allows consistent
group-level estimation despite bounded time-interval lengths. When $T_{m}$
diverges, the bandwidth increases accordingly.

We estimate $\Omega _{v,i,T_{m}}$ using the same centering, bandwidth, and
weights. For $i\in I_{g}$ and $t\in I_{m}$, let 
\begin{equation*}
\hat{v}_{i,t}\equiv \hat{{}\psi}_{\theta \gamma }(z_{i,t})-\bar{\Psi}_{\gamma
\gamma ,g,m}^{-1}\tilde{\Psi}_{\theta \gamma ,g,m}\hat{{}\psi}_{\gamma \gamma
}(z_{i,t})\text{ \ and \ }\tilde{v}_{i,m}\equiv (T_{m}+\log
(2n_{g}))^{-1}\sum_{t\in I_{m}}\hat{v}_{i,t},
\end{equation*}%
where $\hat{{}\psi}_{a\gamma }(z_{i,t})\equiv \partial ^{2}\psi (z_{i,t};\hat{%
{}\phi}_{g,m})/\partial a\partial \gamma $ for $a\in \{ \theta ,\gamma \}$.
The sample covariance function is 
\begin{equation*}
\tilde{\Gamma}_{v,i,m}(j)\equiv (T_{m}-|j|)^{-1}\sum_{t\in \mathcal{T}%
_{j,m}}(\hat{v}_{i,t}-\tilde{v}_{i,m})(\hat{{}\psi}_{\gamma }(z_{i,t+j})-%
\tilde{{}\psi}_{\gamma ,i,m}),
\end{equation*}%
from which we define%
\begin{equation}
\tilde{\Omega}_{v,i,k_{g,m}}\equiv \sum_{|j|\leq k_{g,m}}\left( 1-\frac{|j|}{%
k_{g,m}+1}\right) \tilde{\Gamma}_{v,i,m}(j).  \label{HACE_2}
\end{equation}

Let $\omega _{g,m}\equiv 1-(T_{m}+2\log (2n_{g}))(k_{g,m}+1)(T_{m}+\log
(2n_{g}))^{-2}$. Substituting the estimated derivatives and group-level
covariance estimators into (\ref{Bias_3}) yields 
\begin{equation}
\hat{B}_{\theta }\equiv \hat{H}_{\theta \theta }^{-1}(nT)^{-1}\sum_{g\in 
\mathcal{G}}\sum_{m\in \mathcal{M}}(\hat{A}_{g,m}\tilde{\Omega}_{\gamma
,g,m}-\bar{\Psi}_{\gamma \gamma ,g,m}^{-1}\tilde{\Omega}_{v,g,m}),
\label{B_2_Est}
\end{equation}%
where $\tilde{\Omega}_{\gamma ,g,m}\equiv (n_{g}\omega
_{g,m})^{-1}\sum_{i\in I_{g}}\tilde{\Omega}_{\gamma ,i,k_{g,m}}$ and $\tilde{%
\Omega}_{v,g,m}\equiv (n_{g}\omega _{g,m})^{-1}\sum_{i\in I_{g}}\tilde{\Omega%
}_{v,i,k_{g,m}}$.\footnote{%
The factor $\omega _{g,m}^{-1}$ corrects for finite-sample attenuation
induced by regularized centering; see Section S2 of %
\citet{Hahn_SA_2026}. If $\mathbb{E}[\psi _{\gamma }(z_{i,t})]=0$ for every $%
i\in I_g$, $t\in I_m$, and $(g,m)\in \mathcal{V}_1$, as under correct
specification of the model and grouping structure, both covariance
quantities can be estimated using uncentered sample products, without
regularized centering or attenuation correction. We do not impose this
condition to allow for possible model or grouping misspecification.} Like
the Hessian estimator, $\hat{B}_{\theta }$ uses all groups without requiring
their classification into $\mathcal{V}_{0}$ and $\mathcal{V}_{1}$.
Regularization in $\bar{\Psi}_{\gamma \gamma ,g,m}$\ prevents unstable
inversion for groups with bounded sample sizes and is asymptotically
negligible over $\mathcal{V}_{1}$, while Assumption \ref{A5}(i) controls the
aggregate contribution of $\mathcal{V}_{0}$. The following lemma establishes
consistency at the $(nT)^{-1/2}$ scale.

\begin{lemma}
\label{Bias_Est_Cons} Under Assumptions \ref{A1}, \ref{A2}, \ref{A3}, \ref%
{A4}, \ref{A5}, and \ref{A7}, we have $\hat{B}_{\theta}-B_{\theta}
=o_p((nT)^{-1/2})$.
\end{lemma}

Lemma \ref{Bias_Est_Cons} shows that estimating the leading bias does not
affect the limiting distribution. We therefore define the bias-corrected
estimator 
\begin{equation*}
\hat{{}\theta}^{bc}\equiv \hat{{}\theta}-\hat{B}_{\theta }.
\end{equation*}%
The next subsection develops a consistent estimator of the asymptotic
variance and establishes feasible inference for $\theta ^{\ast }$.

\subsection{Inference\label{subsec:inference}}

We now develop feasible inference for $\theta^{\ast}$ by estimating $%
\Omega_{u,n,T}$, the covariance matrix of the normalized sum of
orthogonalized scores. Combined with the preceding bias correction, this
estimator yields asymptotically valid confidence intervals.

For $i\in I_{g}$ and $t\in I_{m}$, define the estimated orthogonalized score 
\begin{equation*}
\hat{U}_{i,t}\equiv \hat{{}\psi}_{\theta }(z_{i,t})-\tilde{\Psi}_{\theta
\gamma ,g,m}\bar{\Psi}_{\gamma \gamma ,g,m}^{-1}\hat{{}\psi}_{\gamma
}(z_{i,t}).
\end{equation*}%
Here $\hat{{}\psi}_{\theta }(z_{i,t})$ denotes the score with respect to $%
\theta $ evaluated at $\hat{{}\phi}_{g,m}$. For $|j|\leq T-1$, define the
sample autocovariance 
\begin{equation*}
\tilde{\Gamma}_{U,i}(j)\equiv (T-|j|)^{-1}\sum_{t\in \mathcal{T}_{j}}(\hat{U}%
_{i,t}-\tilde{U}_{i})(\hat{U}_{i,t+j}-\tilde{U}_{i})^{\top },
\end{equation*}%
where $\mathcal{T}_{j}\equiv \{t:1\leq t\leq T,\ 1\leq t+j\leq T\}$ and $%
\tilde{U}_{i}\equiv (T+\log (2n))^{-1}\sum_{t\leq T}\hat{U}_{i,t}$. Applying
Bartlett weights and averaging across individuals yields the HAC estimator 
\begin{equation*}
\tilde{\Omega}_{u,n,T}\equiv (n\omega _{n,T})^{-1}\sum_{i\leq n}\tilde{\Omega%
}_{u,i,k_{n,T}},\qquad \tilde{\Omega}_{u,i,k_{n,T}}\equiv \sum_{|j|\leq
k_{n,T}}\left( 1-\frac{|j|}{k_{n,T}+1}\right) \tilde{\Gamma}_{U,i}(j),
\end{equation*}%
where $k_{n,T}\equiv \min \{T-1,\lfloor 2(\log (nT))^{1/2}\rfloor \}$ and $%
\omega _{n,T}\equiv 1-(T+2\log (2n))(k_{n,T}+1)(T+\log (2n))^{-2}$.

As in the bias-correction procedure, regularized centering and the bandwidth
accommodate both bounded and diverging $T$, while $\omega _{n,T}^{-1}$
corrects for the attenuation induced by regularized centering. The
regularized inverse $\bar{\Psi}_{\gamma \gamma ,g,m}^{-1}$ also prevents
unstable inversion for groups with small sample sizes. The consistency of $%
\tilde{\Omega}_{u,n,T}$ is established in Lemma \ref{HAC_Est} of the
Appendix under the following additional assumption.

\begin{assumption}
\label{A8} (i) For every $i$, $\mathbb{E}[U_{i,t}]$ is constant across $t$;
(ii) one of the following conditions holds: (a) $(\log (2n))^{2}T^{-1}=o(1)$%
; or (b) $\mathbb{E}[U_{i,t}]=0$ for every $i$ and $t$; (iii) $|\mathcal{V}%
_{1}|^{1/p}(\log (2nT))^{1/2}\max_{(g,m)\in \mathcal{V}%
_{1}}(n_{g}T_{m})^{-1/2}=o(1)$.
\end{assumption}

Assumption \ref{A8}(i) requires the mean of the orthogonalized score to be
constant over time without imposing stationarity. Part (ii) controls
regularized centering. Condition (a) permits nonzero individual score means
when $T$ diverges and $(\log (2n))^{2}T^{-1}=o(1)$, while condition (b)
permits bounded $T$ when the score has mean zero for every individual and
date. In the latter case, covariance estimation relies on cross-sectional
averaging. Part (iii) controls the effects of parameter estimation over $%
\mathcal{V}_{1}$, while Assumption \ref{A5}(i) ensures that contributions
from $\mathcal{V}_{0}$ are asymptotically negligible.

Combining the consistency of $\hat{H}_{\theta \theta}$ and $\tilde{\Omega}%
_{u,n,T}$ with Lemma \ref{Bias_Est_Cons} and Theorem \ref{Asy_Dnt_Theta}
yields the following result.

\begin{theorem}
\label{Asy_Inference} Under Assumptions \ref{A1}--\ref{A8}, we have 
\begin{equation*}
(\hat{H}_{\theta \theta }^{-1}\tilde{\Omega}_{u,n,T}\hat{H}_{\theta \theta
}^{-1})^{-1/2}(nT)^{1/2}(\hat{{}\theta}^{bc}-\theta ^{\ast })\rightarrow
_{d}N(0,I_{d_{\theta }}).
\end{equation*}
\end{theorem}

Theorem \ref{Asy_Inference} justifies conventional Wald inference based on
the bias-corrected estimator $\hat{{}\theta}^{bc}$, with estimated covariance
matrix 
\begin{equation*}
\widehat{\mathrm{Avar}}(\hat{{}\theta}^{bc})\equiv (nT)^{-1}\hat{H}_{\theta
\theta }^{-1}\tilde{\Omega}_{u,n,T}\hat{H}_{\theta \theta }^{-1}.
\end{equation*}%
Asymptotically valid confidence intervals for individual parameters and
their fixed linear combinations follow directly from the corresponding
estimated standard errors. Algorithm \ref{alg:main} in Appendix \ref{sec:AP1}
gives the steps for computing the corrected estimate and its standard error.

\section{Monte Carlo Simulations\label{sec:simulation}}

This section examines the finite-sample performance of the proposed bias
correction and inference procedures across different panel dimensions and
grouping structures. We consider the binary response model 
\begin{equation}
y_{i,t}=\mathbf{1}\{ \rho
y_{i,t-1}+x_{i,t}\beta+\gamma_{g(i),m(t)}+u_{i,t}>0\},  \label{eq:sim_dgp}
\end{equation}%
where $\rho$ measures state dependence. We set $\beta=1$ and generate 
\begin{equation*}
x_{i,t}=0.3x_{i,t-1}+(1-0.3^{2})^{1/2}\, \xi_{i,t},\qquad \xi_{i,t}\overset{ 
\mathrm{i.i.d.}}{\sim}N(0,1),
\end{equation*}%
with $x_{i,t}$ initialized from its stationary standard normal distribution.
In each replication, we draw $\gamma_{g,m}$ independently from the uniform
distribution on $[-2,2]$ for every group--interval combination. The
theoretical assumptions are interpreted conditional on the realized
group-specific effects. The regressor $x_{i,t}$ and the disturbance $u_{i,t}$
are independent of each other and of the group-specific effects, and both
processes are independent across individuals. We consider three designs:

\textbf{Design 1: Static probit.} We set $\rho=0$ and generate $u_{i,t}$
independently from $N(0,1)$ across individuals and time. The common
parameter is $\theta=\beta$.

\textbf{Design 2: Dynamic probit.} We retain the independent disturbance
specification from Design 1 and set $\rho=0.5$, with $\theta=(\rho,\beta)^{%
\top}$. We initialize outcomes at zero and discard 50 burn-in periods, using
each group's effect from the first observed interval during burn-in.

\textbf{Design 3: Probit with serially correlated disturbances.} We set $%
\rho =0$, $\theta =\beta $, and generate 
\begin{equation*}
u_{i,t}=0.5u_{i,t-1}+(1-0.5^{2})^{1/2}\, \zeta _{i,t},\qquad \zeta _{i,t} 
\overset{\mathrm{i.i.d.}}{\sim }N(0,1).
\end{equation*}%
The disturbances are initialized from their stationary distribution. The
marginal probit specification remains correctly specified, but serial
dependence affects the bias and variance of the pooled estimator.

We consider large panels with $n,T\in \{125,250,500\}$, panels with small
cross sections having $n\in \{10,15,30\}$ and $T\in \{125,250,500\}$, and
short panels with $n\in \{125,250,500\}$ and $T\in \{10,15,30\}$. In large
panels, we obtain $G$ and $M$ by rounding $n^{1/2}$ and $T^{1/2}$,
respectively. We instead round $2^{-1}n^{1/2}$ and $2T^{1/2}$ for small
cross sections, and $2n^{1/2}$ and $2^{-1}T^{1/2}$ for short panels. Thus, $%
GM(nT)^{-1/2}$ remains of constant order and converges to one when both $n$
and $T$ diverge.

The simulation design features highly unbalanced group sizes. In large
panels, $n_{g}=2$ for $g=1,\ldots ,5$ and $T_{m}=2$ for $m=1,\ldots ,5$,
with the remaining individuals and time periods allocated evenly. In panels
with small cross sections, only time groups are unbalanced, while in short
panels only individual groups are unbalanced. Group memberships and time
intervals remain fixed across replications.

For each design, we jointly estimate the common coefficients and
group-specific effects using the pooled probit criterion corresponding to (%
\ref{M_estimator}), with the per-observation contribution 
\begin{equation*}
\psi _{i,t}(\theta ,\gamma _{g,m})=y_{i,t}\log F_{0}(\eta
_{i,t})+(1-y_{i,t})\log F_{0}(-\eta _{i,t}),\qquad \eta _{i,t}=\rho
y_{i,t-1}+x_{i,t}\beta +\gamma _{g,m},
\end{equation*}%
where $F_{0}(\cdot )$ denotes the standard normal CDF.\footnote{
We maximize the likelihood over $\beta \in[0,4]$ and  $\gamma_{g,m}\in[-6,6]$
in all three designs, and additionally over  $\rho \in[0,2]$ in Design~2.
These bounds define a compact, convex  parameter space, as required by
Assumption~\ref{A3}, with all true  parameter values in its interior.}

In Design 3, this criterion is a quasi-log-likelihood because the
disturbances are serially correlated. We implement the bias correction and
inference procedures in Algorithm~\ref{alg:main}. Each configuration uses
10,000 Monte Carlo replications. We report bias, standard deviation (SD),
root mean squared error (RMSE), and empirical coverage of nominal $95\%$
confidence intervals, using the same estimated standard errors for the
uncorrected and bias-corrected intervals.

\begin{table}[p]
\caption{Monte Carlo Results: Large Panels}
\label{tab:sim_a}
\centering
\begin{singlespace}
		\footnotesize
		\setlength{\tabcolsep}{2.5pt}
		\def \arraystretch{1.02}
		\begin{tabularx}{\textwidth}{@{}>{\centering \arraybackslash}p{0.100\textwidth}*{2}{>{\centering \arraybackslash}p{0.045\textwidth}}*{8}{C}@{}}
			\toprule
			& & & \multicolumn{4}{c}{Uncorrected estimator} & \multicolumn{4}{c}{Bias-corrected estimator} \\
			\cmidrule(lr){4-7}\cmidrule(lr){8-11}
			Parameter & $n$ & $T$ & Bias & SD & RMSE & Coverage & Bias & SD & RMSE & Coverage \\
			\midrule
			\multicolumn{11}{@{}l}{\textit{Panel A. Design 1}} \\
			\multirow{9}{*}{$\beta$} & \multirow{3}{*}{125} & 125 & 0.0098 & 0.0181 & 0.0205 & 91.58 & 0.0020 & 0.0179 & 0.0180 & 94.95 \\
			&  & 250 & 0.0074 & 0.0127 & 0.0147 & 90.73 & 0.0012 & 0.0126 & 0.0127 & 94.84 \\
			&  & 500 & 0.0051 & 0.0089 & 0.0102 & 91.04 & 0.0006 & 0.0089 & 0.0089 & 95.02 \\
			& \multirow{3}{*}{250} & 125 & 0.0072 & 0.0126 & 0.0145 & 91.21 & 0.0011 & 0.0125 & 0.0125 & 95.11 \\
			&  & 250 & 0.0054 & 0.0089 & 0.0104 & 90.93 & 0.0006 & 0.0088 & 0.0088 & 95.15 \\
			&  & 500 & 0.0037 & 0.0063 & 0.0073 & 91.06 & 0.0003 & 0.0063 & 0.0063 & 95.03 \\
			& \multirow{3}{*}{500} & 125 & 0.0051 & 0.0089 & 0.0103 & 91.13 & 0.0007 & 0.0089 & 0.0089 & 94.95 \\
			&  & 250 & 0.0037 & 0.0063 & 0.0073 & 91.31 & 0.0003 & 0.0062 & 0.0063 & 94.90 \\
			&  & 500 & 0.0027 & 0.0044 & 0.0051 & 91.09 & 0.0003 & 0.0044 & 0.0044 & 95.19 \\
			\addlinespace[3pt]
			\multicolumn{11}{@{}l}{\textit{Panel B. Design 2}} \\
			\multirow{9}{*}{$\rho$} & \multirow{3}{*}{125} & 125 & $-$0.0147 & 0.0300 & 0.0334 & 92.05 & $-$0.0061 & 0.0297 & 0.0303 & 94.23 \\
			&  & 250 & $-$0.0123 & 0.0214 & 0.0246 & 90.89 & $-$0.0048 & 0.0213 & 0.0218 & 94.41 \\
			&  & 500 & $-$0.0093 & 0.0153 & 0.0179 & 89.67 & $-$0.0036 & 0.0153 & 0.0157 & 93.78 \\
			& \multirow{3}{*}{250} & 125 & $-$0.0109 & 0.0212 & 0.0238 & 91.55 & $-$0.0039 & 0.0210 & 0.0214 & 94.68 \\
			&  & 250 & $-$0.0092 & 0.0150 & 0.0176 & 90.60 & $-$0.0035 & 0.0149 & 0.0153 & 94.44 \\
			&  & 500 & $-$0.0068 & 0.0106 & 0.0126 & 89.91 & $-$0.0024 & 0.0106 & 0.0109 & 94.18 \\
			& \multirow{3}{*}{500} & 125 & $-$0.0071 & 0.0150 & 0.0166 & 92.29 & $-$0.0022 & 0.0149 & 0.0151 & 94.78 \\
			&  & 250 & $-$0.0062 & 0.0105 & 0.0122 & 91.12 & $-$0.0021 & 0.0105 & 0.0107 & 94.72 \\
			&  & 500 & $-$0.0047 & 0.0075 & 0.0089 & 90.67 & $-$0.0016 & 0.0075 & 0.0077 & 94.38 \\
			\addlinespace[3pt]
			\multirow{9}{*}{$\beta$} & \multirow{3}{*}{125} & 125 & 0.0125 & 0.0191 & 0.0229 & 89.54 & 0.0034 & 0.0189 & 0.0192 & 94.54 \\
			&  & 250 & 0.0092 & 0.0132 & 0.0161 & 89.54 & 0.0019 & 0.0131 & 0.0132 & 94.98 \\
			&  & 500 & 0.0064 & 0.0094 & 0.0114 & 89.46 & 0.0010 & 0.0094 & 0.0094 & 95.17 \\
			& \multirow{3}{*}{250} & 125 & 0.0090 & 0.0134 & 0.0161 & 89.43 & 0.0018 & 0.0132 & 0.0134 & 95.01 \\
			&  & 250 & 0.0067 & 0.0094 & 0.0115 & 89.07 & 0.0011 & 0.0093 & 0.0094 & 95.04 \\
			&  & 500 & 0.0046 & 0.0066 & 0.0081 & 88.92 & 0.0005 & 0.0066 & 0.0066 & 94.90 \\
			& \multirow{3}{*}{500} & 125 & 0.0063 & 0.0094 & 0.0113 & 89.74 & 0.0010 & 0.0093 & 0.0094 & 94.76 \\
			&  & 250 & 0.0046 & 0.0066 & 0.0080 & 90.19 & 0.0005 & 0.0065 & 0.0065 & 95.23 \\
			&  & 500 & 0.0032 & 0.0047 & 0.0057 & 89.58 & 0.0003 & 0.0047 & 0.0047 & 95.01 \\
			\addlinespace[3pt]
			\multicolumn{11}{@{}l}{\textit{Panel C. Design 3}} \\
			\multirow{9}{*}{$\beta$} & \multirow{3}{*}{125} & 125 & 0.0152 & 0.0195 & 0.0247 & 86.71 & 0.0052 & 0.0193 & 0.0200 & 93.92 \\
			&  & 250 & 0.0116 & 0.0141 & 0.0182 & 85.43 & 0.0034 & 0.0139 & 0.0143 & 93.33 \\
			&  & 500 & 0.0083 & 0.0098 & 0.0128 & 85.37 & 0.0022 & 0.0097 & 0.0099 & 93.96 \\
			& \multirow{3}{*}{250} & 125 & 0.0111 & 0.0138 & 0.0177 & 86.35 & 0.0030 & 0.0137 & 0.0140 & 94.28 \\
			&  & 250 & 0.0084 & 0.0097 & 0.0129 & 85.26 & 0.0021 & 0.0096 & 0.0098 & 94.12 \\
			&  & 500 & 0.0062 & 0.0068 & 0.0092 & 84.71 & 0.0015 & 0.0068 & 0.0070 & 94.00 \\
			& \multirow{3}{*}{500} & 125 & 0.0077 & 0.0097 & 0.0124 & 86.72 & 0.0018 & 0.0096 & 0.0098 & 94.07 \\
			&  & 250 & 0.0059 & 0.0068 & 0.0090 & 85.53 & 0.0014 & 0.0068 & 0.0069 & 94.06 \\
			&  & 500 & 0.0043 & 0.0048 & 0.0064 & 84.92 & 0.0010 & 0.0048 & 0.0049 & 94.49
			\\
			\bottomrule
		\end{tabularx}
		\medskip
		\begin{minipage}{0.95\textwidth}
			\footnotesize
			\textit{Notes:} This table reports results based on 10,000 Monte Carlo replications
			per configuration. Panels A--C correspond to Designs 1--3.
			For $T=125,250,500$, in that order, the group counts $(G,M)$ are
			$(11,11)$, $(11,16)$, and $(11,22)$ when $n=125$.
			For $n=250$, the pairs are $(16,11)$, $(16,16)$, and $(16,22)$.
			For $n=500$, they are $(22,11)$, $(22,16)$, and $(22,22)$.
			The uncorrected estimator is the pooled M-estimator $\hat{{}\theta}$. SD and RMSE denote the Monte Carlo standard deviation and root mean squared error, respectively. Coverage denotes
			the coverage probability of nominal $95\%$ confidence intervals,
			reported in percent. Bias correction and inference follow
			Algorithm~\ref{alg:main}.
		\end{minipage}
	\end{singlespace}
\end{table}

\begin{table}[!p]
\caption{Monte Carlo Results: Small Cross Sections}
\label{tab:sim_b}
\centering
\begin{singlespace}
		\footnotesize
		\setlength{\tabcolsep}{2.5pt}
		\renewcommand{\arraystretch}{1.02}
		\begin{tabularx}{\textwidth}{@{}>{\centering \arraybackslash}p{0.115\textwidth}*{2}{>{\centering \arraybackslash}p{0.045\textwidth}}*{8}{C}@{}}
			\toprule
			& & & \multicolumn{4}{c}{Uncorrected estimator} & \multicolumn{4}{c}{Bias-corrected estimator} \\
			\cmidrule(lr){4-7}\cmidrule(lr){8-11}
			Parameter & $n$ & $T$ & Bias & SD & RMSE & Coverage & Bias & SD & RMSE & Coverage \\
			\midrule
			\multicolumn{11}{@{}l}{\textit{Panel A. Design 1}} \\
			\multirow{9}{*}{$\beta$} & \multirow{3}{*}{10} & 125 & 0.0556 & 0.0708 & 0.0900 & 86.56 & 0.0119 & 0.0667 & 0.0678 & 94.31 \\
			&  & 250 & 0.0386 & 0.0477 & 0.0614 & 86.93 & 0.0059 & 0.0457 & 0.0461 & 95.04 \\
			&  & 500 & 0.0265 & 0.0328 & 0.0422 & 87.40 & 0.0031 & 0.0318 & 0.0319 & 95.23 \\
			& \multirow{3}{*}{15} & 125 & 0.0369 & 0.0553 & 0.0665 & 88.96 & 0.0067 & 0.0531 & 0.0535 & 94.75 \\
			&  & 250 & 0.0249 & 0.0379 & 0.0453 & 89.76 & 0.0027 & 0.0367 & 0.0368 & 94.87 \\
			&  & 500 & 0.0172 & 0.0265 & 0.0316 & 89.75 & 0.0014 & 0.0259 & 0.0259 & 94.93 \\
			& \multirow{3}{*}{30} & 125 & 0.0264 & 0.0383 & 0.0465 & 88.72 & 0.0034 & 0.0371 & 0.0373 & 95.10 \\
			&  & 250 & 0.0182 & 0.0263 & 0.0320 & 89.55 & 0.0014 & 0.0257 & 0.0258 & 95.41 \\
			&  & 500 & 0.0126 & 0.0184 & 0.0223 & 89.50 & 0.0007 & 0.0181 & 0.0181 & 95.09 \\
			\addlinespace[3pt]
			\multicolumn{11}{@{}l}{\textit{Panel B. Design 2}} \\
			\multirow{9}{*}{$\rho$} & \multirow{3}{*}{10} & 125 & $-$0.0698 & 0.1102 & 0.1304 & 88.62 & $-$0.0380 & 0.1055 & 0.1121 & 93.24 \\
			&  & 250 & $-$0.0562 & 0.0777 & 0.0959 & 86.40 & $-$0.0295 & 0.0753 & 0.0809 & 92.47 \\
			&  & 500 & $-$0.0442 & 0.0540 & 0.0698 & 85.72 & $-$0.0229 & 0.0528 & 0.0576 & 92.60 \\
			& \multirow{3}{*}{15} & 125 & $-$0.0462 & 0.0877 & 0.0991 & 90.78 & $-$0.0253 & 0.0850 & 0.0887 & 93.82 \\
			&  & 250 & $-$0.0369 & 0.0618 & 0.0720 & 89.67 & $-$0.0195 & 0.0604 & 0.0635 & 93.47 \\
			&  & 500 & $-$0.0284 & 0.0431 & 0.0516 & 89.44 & $-$0.0111 & 0.0425 & 0.0439 & 94.19 \\
			& \multirow{3}{*}{30} & 125 & $-$0.0330 & 0.0612 & 0.0695 & 90.56 & $-$0.0174 & 0.0597 & 0.0622 & 93.99 \\
			&  & 250 & $-$0.0282 & 0.0433 & 0.0517 & 88.79 & $-$0.0152 & 0.0425 & 0.0452 & 93.24 \\
			&  & 500 & $-$0.0213 & 0.0304 & 0.0371 & 88.79 & $-$0.0084 & 0.0301 & 0.0312 & 93.95 \\
			\addlinespace[3pt]
			\multirow{9}{*}{$\beta$} & \multirow{3}{*}{10} & 125 & 0.0692 & 0.0752 & 0.1022 & 83.31 & 0.0195 & 0.0707 & 0.0733 & 94.29 \\
			&  & 250 & 0.0466 & 0.0514 & 0.0694 & 83.68 & 0.0091 & 0.0490 & 0.0499 & 94.44 \\
			&  & 500 & 0.0328 & 0.0350 & 0.0479 & 83.92 & 0.0056 & 0.0338 & 0.0342 & 94.66 \\
			& \multirow{3}{*}{15} & 125 & 0.0432 & 0.0584 & 0.0726 & 88.17 & 0.0089 & 0.0559 & 0.0566 & 94.91 \\
			&  & 250 & 0.0308 & 0.0402 & 0.0507 & 87.62 & 0.0052 & 0.0388 & 0.0392 & 95.11 \\
			&  & 500 & 0.0219 & 0.0281 & 0.0356 & 87.22 & 0.0032 & 0.0274 & 0.0276 & 95.05 \\
			& \multirow{3}{*}{30} & 125 & 0.0314 & 0.0402 & 0.0510 & 87.03 & 0.0052 & 0.0388 & 0.0392 & 94.95 \\
			&  & 250 & 0.0222 & 0.0279 & 0.0357 & 86.94 & 0.0027 & 0.0272 & 0.0274 & 95.23 \\
			&  & 500 & 0.0157 & 0.0198 & 0.0252 & 86.87 & 0.0016 & 0.0194 & 0.0195 & 94.44 \\
			\addlinespace[3pt]
			\multicolumn{11}{@{}l}{\textit{Panel C. Design 3}} \\
			\multirow{9}{*}{$\beta$} & \multirow{3}{*}{10} & 125 & 0.0847 & 0.0773 & 0.1146 & 77.39 & 0.0317 & 0.0727 & 0.0793 & 92.51 \\
			&  & 250 & 0.0617 & 0.0535 & 0.0817 & 74.68 & 0.0214 & 0.0511 & 0.0554 & 92.05 \\
			&  & 500 & 0.0435 & 0.0367 & 0.0569 & 74.73 & 0.0139 & 0.0354 & 0.0381 & 92.42 \\
			& \multirow{3}{*}{15} & 125 & 0.0541 & 0.0593 & 0.0803 & 83.67 & 0.0179 & 0.0568 & 0.0596 & 93.67 \\
			&  & 250 & 0.0402 & 0.0421 & 0.0582 & 81.04 & 0.0130 & 0.0408 & 0.0428 & 93.08 \\
			&  & 500 & 0.0281 & 0.0289 & 0.0403 & 81.90 & 0.0072 & 0.0283 & 0.0292 & 93.59 \\
			& \multirow{3}{*}{30} & 125 & 0.0388 & 0.0415 & 0.0568 & 82.91 & 0.0114 & 0.0401 & 0.0417 & 93.64 \\
			&  & 250 & 0.0286 & 0.0292 & 0.0409 & 81.65 & 0.0080 & 0.0285 & 0.0296 & 93.30 \\
			&  & 500 & 0.0206 & 0.0203 & 0.0290 & 80.63 & 0.0049 & 0.0200 & 0.0206 & 93.90
			\\
			\bottomrule
		\end{tabularx}
		\par
		\medskip
		\begin{minipage}{0.95\textwidth}
			\footnotesize
			\textit{Notes:} This table reports results based on 10,000 Monte Carlo replications
			per configuration. Panels A--C correspond to Designs 1--3.
			For $T=125,250,500$, in that order, the group counts $(G,M)$ are
			$(2,22)$, $(2,32)$, and $(2,45)$ for both $n=10$ and $n=15$.
			For $n=30$, the corresponding pairs are $(3,22)$, $(3,32)$, and $(3,45)$.
			The uncorrected estimator is the pooled M-estimator $\hat{{}\theta}$. SD and RMSE denote the Monte Carlo standard deviation and root mean squared error, respectively. Coverage denotes
			the coverage probability of nominal $95\%$ confidence intervals,
			reported in percent. Bias correction and inference follow
			Algorithm~\ref{alg:main}.
			
		\end{minipage}
	\end{singlespace}
\end{table}

\begin{table}[!p]
\caption{Monte Carlo Results: Short Panels}
\label{tab:sim_c}
\centering
\begin{singlespace}
		\footnotesize
		\setlength{\tabcolsep}{2.5pt}
		\def \arraystretch{1.02}
		\begin{tabularx}{\textwidth}{@{}>{\centering \arraybackslash}p{0.115\textwidth}*{2}{>{\centering \arraybackslash}p{0.045\textwidth}}*{8}{C}@{}}
			\toprule
			& & & \multicolumn{4}{c}{Uncorrected estimator} & \multicolumn{4}{c}{Bias-corrected estimator} \\
			\cmidrule(lr){4-7}\cmidrule(lr){8-11}
			Parameter & $n$ & $T$ & Bias & SD & RMSE & Coverage & Bias & SD & RMSE & Coverage \\
			\midrule
			\multicolumn{11}{@{}l}{\textit{Panel A. Design 1}} \\
			\multirow{9}{*}{$\beta$} & \multirow{3}{*}{125} & 10 & 0.0537 & 0.0712 & 0.0892 & 86.74 & 0.0092 & 0.0672 & 0.0679 & 94.44 \\
			&  & 15 & 0.0353 & 0.0557 & 0.0659 & 89.64 & 0.0045 & 0.0534 & 0.0536 & 94.92 \\
			&  & 30 & 0.0248 & 0.0380 & 0.0454 & 89.65 & 0.0014 & 0.0368 & 0.0369 & 95.08 \\
			& \multirow{3}{*}{250} & 10 & 0.0380 & 0.0488 & 0.0619 & 86.84 & 0.0051 & 0.0467 & 0.0470 & 94.60 \\
			&  & 15 & 0.0250 & 0.0381 & 0.0456 & 89.58 & 0.0025 & 0.0369 & 0.0370 & 94.99 \\
			&  & 30 & 0.0186 & 0.0267 & 0.0325 & 88.80 & 0.0015 & 0.0261 & 0.0262 & 94.73 \\
			& \multirow{3}{*}{500} & 10 & 0.0262 & 0.0331 & 0.0422 & 86.87 & 0.0028 & 0.0320 & 0.0321 & 94.94 \\
			&  & 15 & 0.0169 & 0.0264 & 0.0313 & 89.81 & 0.0010 & 0.0258 & 0.0259 & 95.21 \\
			&  & 30 & 0.0126 & 0.0188 & 0.0227 & 89.15 & 0.0007 & 0.0185 & 0.0185 & 94.59 \\
			\addlinespace[3pt]
			\multicolumn{11}{@{}l}{\textit{Panel B. Design 2}} \\
			\multirow{9}{*}{$\rho$} & \multirow{3}{*}{125} & 10 & $-$0.0776 & 0.1111 & 0.1355 & 87.47 & $-$0.0535 & 0.1061 & 0.1188 & 91.90 \\
			&  & 15 & $-$0.0571 & 0.0903 & 0.1068 & 88.64 & $-$0.0356 & 0.0874 & 0.0944 & 92.85 \\
			&  & 30 & $-$0.0452 & 0.0631 & 0.0776 & 87.43 & $-$0.0249 & 0.0617 & 0.0665 & 92.66 \\
			& \multirow{3}{*}{250} & 10 & $-$0.0563 & 0.0779 & 0.0961 & 87.45 & $-$0.0379 & 0.0752 & 0.0842 & 92.00 \\
			&  & 15 & $-$0.0422 & 0.0625 & 0.0754 & 88.84 & $-$0.0261 & 0.0610 & 0.0664 & 92.97 \\
			&  & 30 & $-$0.0323 & 0.0438 & 0.0544 & 87.80 & $-$0.0148 & 0.0431 & 0.0456 & 93.53 \\
			& \multirow{3}{*}{500} & 10 & $-$0.0391 & 0.0542 & 0.0669 & 87.91 & $-$0.0255 & 0.0529 & 0.0587 & 92.21 \\
			&  & 15 & $-$0.0297 & 0.0438 & 0.0529 & 89.00 & $-$0.0179 & 0.0430 & 0.0466 & 92.98 \\
			&  & 30 & $-$0.0228 & 0.0306 & 0.0381 & 87.72 & $-$0.0102 & 0.0302 & 0.0319 & 93.57 \\
			\addlinespace[3pt]
			\multirow{9}{*}{$\beta$} & \multirow{3}{*}{125} & 10 & 0.0682 & 0.0752 & 0.1015 & 83.59 & 0.0183 & 0.0707 & 0.0730 & 94.53 \\
			&  & 15 & 0.0451 & 0.0591 & 0.0743 & 87.63 & 0.0099 & 0.0564 & 0.0573 & 94.52 \\
			&  & 30 & 0.0329 & 0.0404 & 0.0522 & 86.68 & 0.0059 & 0.0390 & 0.0394 & 95.12 \\
			& \multirow{3}{*}{250} & 10 & 0.0474 & 0.0512 & 0.0698 & 83.57 & 0.0102 & 0.0488 & 0.0499 & 94.70 \\
			&  & 15 & 0.0320 & 0.0402 & 0.0513 & 86.96 & 0.0060 & 0.0388 & 0.0393 & 95.04 \\
			&  & 30 & 0.0232 & 0.0283 & 0.0366 & 86.16 & 0.0032 & 0.0276 & 0.0278 & 94.79 \\
			& \multirow{3}{*}{500} & 10 & 0.0315 & 0.0351 & 0.0471 & 84.03 & 0.0048 & 0.0339 & 0.0342 & 94.82 \\
			&  & 15 & 0.0214 & 0.0284 & 0.0355 & 87.42 & 0.0029 & 0.0277 & 0.0278 & 94.66 \\
			&  & 30 & 0.0156 & 0.0197 & 0.0252 & 87.33 & 0.0015 & 0.0193 & 0.0194 & 94.69 \\
			\addlinespace[3pt]
			\multicolumn{11}{@{}l}{\textit{Panel C. Design 3}} \\
			\multirow{9}{*}{$\beta$} & \multirow{3}{*}{125} & 10 & 0.0841 & 0.0783 & 0.1149 & 76.33 & 0.0327 & 0.0735 & 0.0804 & 92.18 \\
			&  & 15 & 0.0576 & 0.0596 & 0.0829 & 81.75 & 0.0210 & 0.0570 & 0.0608 & 93.18 \\
			&  & 30 & 0.0431 & 0.0417 & 0.0600 & 80.12 & 0.0143 & 0.0403 & 0.0428 & 93.29 \\
			& \multirow{3}{*}{250} & 10 & 0.0583 & 0.0525 & 0.0785 & 76.82 & 0.0202 & 0.0501 & 0.0540 & 92.58 \\
			&  & 15 & 0.0409 & 0.0419 & 0.0585 & 81.53 & 0.0141 & 0.0405 & 0.0429 & 92.95 \\
			&  & 30 & 0.0304 & 0.0285 & 0.0417 & 80.47 & 0.0086 & 0.0278 & 0.0291 & 93.86 \\
			& \multirow{3}{*}{500} & 10 & 0.0396 & 0.0358 & 0.0534 & 77.52 & 0.0124 & 0.0346 & 0.0368 & 93.10 \\
			&  & 15 & 0.0276 & 0.0287 & 0.0398 & 82.11 & 0.0086 & 0.0280 & 0.0293 & 93.49 \\
			&  & 30 & 0.0210 & 0.0201 & 0.0291 & 80.30 & 0.0055 & 0.0197 & 0.0205 & 93.59
			\\
			\bottomrule
		\end{tabularx}
		\par
		\medskip
		\begin{minipage}{0.95\textwidth}
			\footnotesize
			\textit{Notes:} This table reports results based on 10,000 Monte Carlo replications
			per configuration. Panels A--C correspond to Designs 1--3.
			For $T=10,15,30$, in that order, the group counts $(G,M)$ are
			$(22,2)$, $(22,2)$, and $(22,3)$ when $n=125$.
			For $n=250$, the pairs are $(32,2)$, $(32,2)$, and $(32,3)$.
			For $n=500$, they are $(45,2)$, $(45,2)$, and $(45,3)$.
			The uncorrected estimator is the pooled M-estimator $\hat{{}\theta}$. SD and RMSE denote the Monte Carlo standard deviation and root mean squared error, respectively. Coverage denotes
			the coverage probability of nominal $95\%$ confidence intervals,
			reported in percent. Bias correction and inference follow
			Algorithm~\ref{alg:main}.
		\end{minipage}
	\end{singlespace}
\end{table}

In the following discussion, averages assign equal weight to each reported
coefficient--design--sample-size combination. Each table contains 36
entries: 9 for Design~1, 18 for Design~2, and 9 for Design~3. Coverage
probabilities and absolute bias-to-SD ratios are averaged across individual
entries, while percentage reductions in RMSE are calculated for each entry
relative to the uncorrected estimator before averaging.

Table~\ref{tab:sim_a} reports results for large panels. The average coverage
probability of nominal $95\%$ confidence intervals increases from $89.31\%$
for intervals based on the pooled M-estimator to $94.60\%$ for those based
on the bias-corrected estimator. The coverage probabilities of the latter
intervals range from $93.33\%$ to $95.23\%$. Bias correction reduces the
positive bias in $\beta$ and the negative bias in $\rho$ across all
configurations. The average ratio of absolute bias to SD decreases from $0.67
$ to $0.15$, while RMSE declines by $16.3\%$ on average. These improvements
primarily reflect bias reduction and are particularly pronounced under
serial dependence (Design~3), where average coverage increases from $85.67\%$
to $94.03\%$ and RMSE declines by $22.2\%$ on average.

Table~\ref{tab:sim_b} reports results for panels with small cross sections.
Average coverage increases from $85.81\%$ to $94.08\%$, while RMSE declines
by $22.0\%$ on average. Substantial bias reductions occur even when $n=10$.
For example, in Design~2 with $(n,T)=(10,125)$, the bias in $\rho$ changes
from $-0.0698$ to $-0.0380$, while the bias in $\beta$ decreases from $0.0692
$ to $0.0195$. The corresponding coverage probabilities increase from $%
88.62\%$ to $93.24\%$ and from $83.31\%$ to $94.29\%$, respectively. Under
serial dependence (Design~3), average coverage increases from $79.84\%$ to $%
93.13\%$ and RMSE declines by $28.8\%$ on average. At $(n,T)=(10,125)$, bias
correction reduces the bias in $\beta$ from $0.0847$ to $0.0317$ and RMSE
from $0.1146$ to $0.0793$.

Table~\ref{tab:sim_c} reports results for short panels. Average coverage
increases from $85.55\%$ to $93.87\%$, while RMSE declines by $21.9\%$ on
average. In Design~1 with $(n,T)=(125,10)$, the bias in $\beta$ decreases
from $0.0537$ to $0.0092$, and coverage increases from $86.74\%$ to $94.44\%$%
. In Design~2 at the same sample size, the negative bias in $\rho$ decreases
in magnitude from $0.0776$ to $0.0535$, and coverage increases from $87.47\%$
to $91.90\%$. Increasing $n$ to 500 while holding $T=10$ further reduces the
corrected absolute bias to $0.0255$, with coverage of $92.21\%$. Under
serial dependence (Design~3), average coverage increases from $79.66\%$ to $%
93.14\%$, and RMSE declines by $28.9\%$ on average.

Overall, across all 108 reported coefficient--configuration combinations,
bias correction reduces absolute bias and RMSE and brings the coverage
probabilities of confidence intervals closer to the nominal $95\%$ level.
These improvements hold across all three panel configurations despite highly
unbalanced grouping structures, including groups with only two individuals
or two time periods. Because confidence intervals based on the uncorrected
and bias-corrected estimators use the same estimated standard errors, the
coverage improvements reflect more accurate centering rather than changes in
interval width.

\FloatBarrier

\section{Empirical Application\label{sec:empirics}}

The term spread is widely used as an indicator of recession risk. An
inverted yield curve has preceded many recessions in advanced economies %
\citep{EstrellaHardouvelis1991,EstrellaMishkin1998,BernardGerlach1998} and
is commonly used in recession forecasting \citep{RudebuschWilliams2009}. %
\citet{ChinnKucko2015} document variation in this predictive relationship
across countries and historical periods. We examine the relationship between
the term spread and subsequent recessions under various grouping structures
that allow unobserved heterogeneity to vary across countries and over time.

We estimate a probit model relating the term spread and short-term interest
rate in quarter $t$ to the probability of recession four quarters ahead. The
coefficients on these two variables are common across countries and time,
while group-specific effects capture unobserved heterogeneity. Including the
short-term interest rate allows us to assess the relationship between the
term spread and recession risk conditional on the level of short-term
interest rates \citep{Wright2006}. Specifically, we consider 
\begin{equation}
\mathbb{P}\left( R_{i,t+4}=1\mid s_{i,t},r_{i,t},\gamma _{i,t}\right)
=F_{0}\left( \beta _{1}s_{i,t}+\beta _{2}r_{i,t}+\gamma _{i,t}\right) ,
\label{eq:recession_model}
\end{equation}%
where $F_{0}(\cdot )$ is the standard normal CDF, $R_{i,t+4}$ indicates
whether country $i$ is in recession in quarter $t+4$, $s_{i,t}$ is the
ten-year government bond yield minus the three-month interest rate, and $%
r_{i,t}$ is the three-month interest rate. Both interest-rate variables are
quarterly averages measured in percentage points. The fixed effect $\gamma
_{i,t}\equiv \gamma _{g(i),m(t)}$ captures unobserved heterogeneity
according to the grouping structures specified below.

Our data are obtained from FRED \citep{FRED}, primarily using OECD Main
Economic Indicators \citep{OECDMEI} for real GDP growth, ten-year government
bond yields, and short-term interest rates. We use the three-month Treasury
bill rate for the United States \citep{TB3MS} and extend Australia's
bank-bill series using the interbank rate after 2023. Quarterly interest
rates are calculated as averages of monthly observations. The baseline
sample covers Australia, Canada, France, Germany, the United Kingdom, and
the United States from 1970Q2 through 2024Q4, yielding a balanced panel with 
$n=6$, $T=219$, and $nT=1{,}314$. Following \citet{HardingPagan2002}, we
identify recessions by applying the quarterly Bry--Boschan dating procedure
to an accumulated log real GDP index, imposing minimum phase and cycle
lengths of two and five quarters, respectively. Recessions are dated from
the quarter following a peak through the subsequent trough. We retain
recession outcomes through 2025Q4 for the four-quarter-ahead analysis, using
GDP data through 2026Q2 to identify turning points near the end of this
period. The data contain 43 recession episodes across the six countries.

In the baseline specification, each country forms a separate individual
group, and the sample period is divided into three historically motivated
time groups: 1970--1984, 1985--2007, and 2008--2024. These periods broadly
correspond to inflation and disinflation, the Great Moderation, and the
global financial crisis and subsequent years. With $G=6$ and $M=3$, this
specification allows baseline recession risk to evolve differently across
countries and historical periods, while avoiding shorter time groups. We use
it as an economically motivated benchmark rather than selecting the baseline
by an information criterion.

Table~\ref{tab:recession} compares the baseline specification with five
alternative grouping structures: a pooled specification ($G=M=1$),
time-group effects ($G=1$, $M=3$), country effects ($G=6$, $M=1$), and
country--time-group effects with four or five time groups ($G=6$, $M=4$ or $%
5$). Following \citet{ChinnKucko2015}, the four-time-group specification
divides 1985--2007 into 1985--1997 and 1998--2007. The five-time-group
specification further divides 1970--1984 into 1970--1978 and 1979--1984,
yielding nested time partitions. All specifications use the same
observations and impose common interest-rate coefficients across countries
and time, while allowing different patterns of unobserved heterogeneity. For
each specification, we report the pooled M-estimator and its bias-corrected
counterpart, together with the Akaike information criterion (AIC) and
Bayesian information criterion (BIC) for model comparison.

\begin{table}[!t]
\caption{Recession Risk under Alternative Grouping Structures}
\label{tab:recession}\centering
{\footnotesize \  \setlength{\tabcolsep}{1.8pt} 
\begin{tabularx}{0.95\textwidth}{
				@{}p{0.24\textwidth}
				>{\centering \arraybackslash}p{0.044\textwidth}
				*{4}{C} *{2}{>{\centering \arraybackslash}p{0.073\textwidth}}@{}
			}
			\toprule
			& &
			\multicolumn{2}{c}{Term spread ($\beta_1$)} &
			\multicolumn{2}{c}{Short rate ($\beta_2$)} &
			\multicolumn{2}{c}{Fit} \\
			\cmidrule(lr){3-4}\cmidrule(lr){5-6}\cmidrule(lr){7-8}
			Grouping structure & $GM$
			& QMLE & BC & QMLE & BC & AIC & BIC \\
			\midrule
			Pooled
			& 1
			& $-0.292$\rlap{$^{***}$} & $-0.291$\rlap{$^{***}$}
			& $\phantom{-}0.014$ & $\phantom{-}0.014$ & 796.60 & 812.14 \\
			& & (0.054) & (0.054) & (0.021) & (0.021) & & \\
			\addlinespace[2pt]
			Time-group effects
			& 3
			& $-0.346$\rlap{$^{***}$} & $-0.344$\rlap{$^{***}$}
			& $-0.017$ & $-0.017$ & 782.91 & 808.81 \\
			& & (0.069) & (0.069) & (0.033) & (0.033) & & \\
			\addlinespace[2pt]
			Country effects
			& 6
			& $-0.294$\rlap{$^{***}$} & $-0.291$\rlap{$^{***}$}
			& $\phantom{-}0.031$ & $\phantom{-}0.030$ & 776.11 & 817.56 \\
			& & (0.053) & (0.053) & (0.021) & (0.021) & & \\
			\addlinespace[2pt]
			Country $\times$ 3 time groups
			& 18
			& $-0.350$\rlap{$^{***}$} & $-0.340$\rlap{$^{***}$}
			& $\phantom{-}0.027$ & $\phantom{-}0.026$ & 757.47 & 861.08 \\
			& & (0.076) & (0.076) & (0.035) & (0.035) & & \\
			\addlinespace[2pt]
			Country $\times$ 4 time groups
			& 24
			& $-0.322$\rlap{$^{***}$} & $-0.313$\rlap{$^{***}$}
			& $\phantom{-}0.066$ & $\phantom{-}0.062$ & 750.10 & 884.80 \\
			& & (0.081) & (0.081) & (0.040) & (0.040) & & \\
			\addlinespace[2pt]
			Country $\times$ 5 time groups
			& 30
			& $-0.363$\rlap{$^{***}$} & $-0.351$\rlap{$^{***}$}
			& $\phantom{-}0.047$ & $\phantom{-}0.041$ & 752.66 & 918.45 \\
			& & (0.088) & (0.088) & (0.046) & (0.046) & & \\
			\bottomrule
		\end{tabularx}
}
\par
{\footnotesize \medskip 
\begin{minipage}{0.95\textwidth}
			\footnotesize
			\textit{Notes:} This table reports estimates of
			(\ref{eq:recession_model}) using six countries
			over 1970Q2--2024Q4 ($nT=1{,}314$).
			Recession outcomes are measured four quarters ahead.
			$G$ and $M$ denote the numbers of individual and
			time groups. The three-time-group partition covers
			1970--1984, 1985--2007, and 2008--2024.
			The four-time-group partition further divides
			1985--2007 into 1985--1997 and 1998--2007.
			The five-time-group partition additionally divides
			1970--1984 into 1970--1978 and 1979--1984.
			QMLE (quasi-maximum likelihood estimator) and BC denote the pooled M-estimator and its bias-corrected
			counterpart. AIC is computed as minus twice the maximized
			quasi-log-likelihood plus $2(GM+2)$, while BIC replaces
			this penalty with $\log(nT)(GM+2)$.
			Lower values are preferred under each criterion.
			Standard errors, computed using the proposed inference
			procedure, are in parentheses.
			$^{*}$, $^{**}$, and $^{***}$ indicate significance
			at the 10, 5, and 1 percent levels, respectively,
			based on two-sided standard normal tests.
		\end{minipage}
}
\end{table}

Table~\ref{tab:recession} shows that the term-spread coefficient is negative
and significant at the one percent level under all six grouping structures.
In the baseline specification, bias correction changes the estimate from $%
-0.350$ to $-0.340$, leaving its magnitude largely unchanged. In contrast,
the bias-corrected short-rate coefficients vary in sign and magnitude across
grouping structures, ranging from $-0.017$ under common time-group effects
to $0.062$ under country effects interacted with four time groups. None is
significant at the ten percent level. AIC favors country effects interacted
with four time groups, whereas BIC favors three time-group effects common to
all countries. This difference reflects the larger penalty imposed by BIC on
additional group-specific effects.

To assess the economic magnitude of the relationship between the term spread
and recession probability, we compute the sample-average derivative of the
fitted recession probability with respect to the term spread under the
baseline specification. Specifically, we hold the bias-corrected slope
coefficients fixed, reestimate the group-specific effects, and evaluate the
derivatives at the observed interest rates, holding the short rate fixed.
The resulting sample-average derivative is $-5.1$ percentage points of
recession probability for a one-percentage-point increase in the term
spread. Thus, as a local approximation, a narrowing of the term spread by $%
0.1$ percentage points is associated with an increase in fitted recession
probability of approximately $0.5$ percentage points on average.

\begin{figure}[t]
\caption{Interest Rates and Recession Risk across Forecasting Horizons}
\label{fig:rec_horizons}\centering
\includegraphics[width=0.98\textwidth]{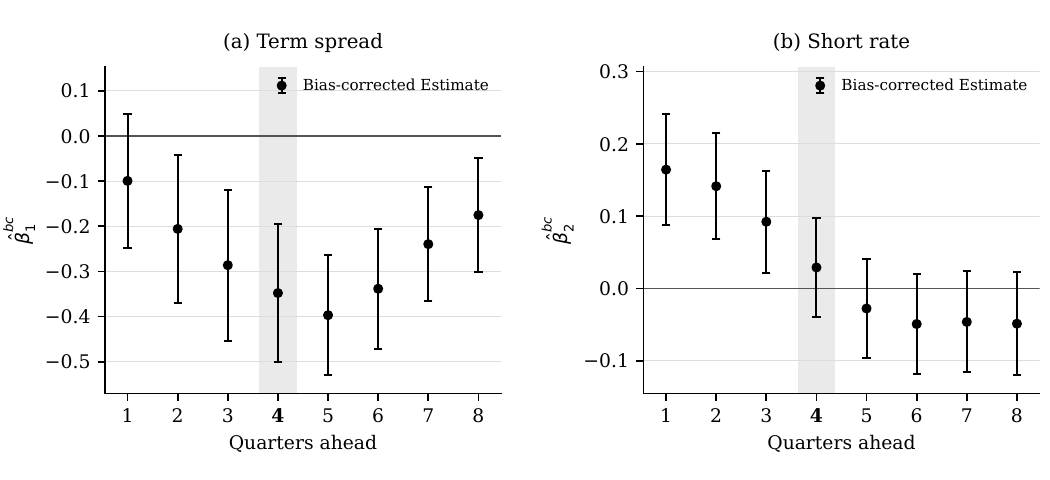}
\medskip 
\begin{minipage}{0.95\textwidth}
		\footnotesize
		\textit{Notes:} This figure reports bias-corrected estimates of the term-spread coefficient
		in panel (a) and the short-rate coefficient in panel (b) for recession outcomes at horizons $h=1,\ldots,8$.
		Estimation uses six countries over 1970Q2--2023Q4 ($nT=1{,}290$),
		with country-specific effects for three time groups: 1970--1984,
		1985--2007, and 2008--2023. All parameters are reestimated for
		each horizon. Dots denote point estimates, vertical bars indicate pointwise $95\%$ confidence intervals, and shaded bands highlight the four-quarter horizon.
	\end{minipage}
\end{figure}

We also examine how the relationship between interest rates and subsequent
recessions varies across horizons. Following \citet{EstrellaMishkin1998}, we
consider horizons of one to eight quarters by replacing $R_{i,t+4}$ in (\ref%
{eq:recession_model}) with $R_{i,t+h}$ and reestimating the baseline
specification with $G=6$ and $M=3$ for each $h=1,\ldots,8$. The three time
groups are 1970--1984, 1985--2007, and 2008--2023. To ensure comparability
across horizons, we use the same interest-rate observations from 1970Q2
through 2023Q4 ($nT=1{,}290$). This shorter sample, compared with
1970Q2--2024Q4 ($nT=1{,}314$) in Table~\ref{tab:recession}, explains why the
four-quarter coefficient estimates in Figure~\ref{fig:rec_horizons} differ
from those in the table. Recession outcomes are available through 2025Q4,
allowing 2023Q4 to serve as the last common forecast origin for all eight
horizons.

Figure~\ref{fig:rec_horizons}(a) shows that the bias-corrected term-spread
coefficient is negative at every horizon. Its $95\%$ confidence intervals
lie entirely below zero at horizons of two through eight quarters, while the
interval at one quarter includes zero. The absolute magnitude of the point
estimates increases from $0.100$ at one quarter to $0.397$ at five quarters
before declining to $0.175$ at eight quarters. This apparent peak describes
the pattern of point estimates; the reported $95\%$ confidence intervals are
pointwise and do not establish statistically significant differences across
horizons. Figure~\ref{fig:rec_horizons}(b) shows that the association with
the level of short-term interest rates is concentrated at shorter horizons.
The bias-corrected short-rate coefficient decreases from $0.164$ at one
quarter to $0.092$ at three quarters, with its $95\%$ confidence intervals
lying entirely above zero at these horizons. At horizons of four through
eight quarters, the confidence intervals include zero. These results suggest
that the term spread contains information about recession risk over longer
horizons, while the additional association with the level of short-term
interest rates is concentrated in the near term.

Overall, this application illustrates the proposed framework in panels with
small cross sections and long time dimensions. The term-spread coefficient
is negative across the grouping structures and horizons considered, whereas
the short-rate coefficient is statistically significant only at horizons of
one to three quarters in the horizon analysis. Bias correction produces
modest changes in the coefficient estimates. The proposed standard errors
account for serial dependence within countries under the maintained
assumption of cross-country independence, while allowing country-specific
effects to vary across time groups.

\section{Conclusion\label{sec:conclusion}}

This paper develops a unified framework for estimation and inference in
linear and nonlinear panel models with grouped heterogeneity. Taking the
grouping structure as given, we allow unobserved effects to be shared across
individuals and vary over time, while accommodating potentially many
group-specific nuisance parameters.

We derive an asymptotic expansion of the pooled M-estimator that
characterizes the leading incidental-parameter bias. Subject to the stated
restrictions on the grouping structure, our theory allows either $n$ or $T$
to remain bounded while the other diverges, as well as joint divergence of
both dimensions. It also accommodates diverging numbers of individual and
time groups, highly unequal group sample sizes, some of which remain
bounded, and nonstationary data. We develop feasible analytical bias correction and consistent HAC covariance estimators for scalar group-specific effects, yielding asymptotically valid
inference based on the bias-corrected estimator.

Monte Carlo simulations demonstrate substantial reductions in estimation
bias and root mean squared error and improvements in confidence interval
coverage, particularly under serial dependence and when one panel dimension
is small. An empirical application to recession risk finds negative and
statistically significant bias-corrected four-quarter term-spread
coefficients across all six grouping structures. The corresponding
short-rate estimates vary in sign and magnitude, but all six $90\%$
confidence intervals include zero. In the baseline specification, the
bias-corrected term-spread coefficient is negative at all eight forecasting
horizons, although its pointwise $95\%$ confidence interval includes zero at
one quarter. The short-rate coefficient is statistically significant at the
five percent level only at horizons of one to three quarters.

Overall, the framework facilitates the use of flexible group-specific
effects in empirical panel models while accounting for the
incidental-parameter bias arising from their estimation.

\bigskip \bigskip \bigskip \bigskip

\appendix

\setcounter{theorem}{0} \renewcommand{\thetheorem}{A\arabic{theorem}}

\begin{center}
{\LARGE \textbf{Appendix}}
\end{center}

The Appendix consists of three parts. Appendix \ref{sec:AP1} presents the
implementation algorithm for bias correction and inference based on the
pooled M-estimator. Appendix \ref{sec:AP2} provides the proofs of the main
theoretical results in Section \ref{sec:theory}, while Appendix \ref{sec:AP3}
contains the auxiliary lemmas used in these proofs.

\section{Algorithm\label{sec:AP1}}

\noindent \textsc{Algorithm \ref{sec:AP1}\label{alg:main} (Bias correction
and inference).} Given the observations $\{z_{i,t}\}_{i\leq n,t\leq T}$ and
known partitions $\{I_g\}_{g\in \mathcal{G}}$ and $\{I_m\}_{m\in \mathcal{M}%
} $, implement the following steps for scalar group-specific fixed effects.

\begin{enumerate}
\item \textbf{Estimate the parameters.} Obtain $\hat{{}\theta}$ and $\{ \hat{%
{}\gamma}_{g,m}\}$ from (\ref{M_estimator}). Evaluate the first-, second-, and
third-order derivatives of $\psi$ at $\hat{{}\phi}_{g,m}=(\hat{{}\theta}^{\top},%
\hat{{}\gamma}_{g,m})^{\top}$.

\item \textbf{Estimate the population derivatives.} Compute $\tilde{\Psi}%
_{ab,g,m}$ and $\tilde{\Psi}_{a\gamma \gamma,g,m}$ using (\ref{2nd_Derv_Est}%
)--(\ref{3rd_Derv_Est}). Construct the regularized derivative $\bar{\Psi}%
_{\gamma \gamma,g,m}$ and calculate $\hat{A}_{g,m}$ and $\hat{H}_{\theta
\theta}$ from (\ref{A_gm_Est}) and (\ref{Hessian_Est}).

\item \textbf{Correct the incidental-parameter bias.} Using the regularized
centering, Bartlett weights, and bandwidth $k_{g,m}$, compute the
individual-level HAC estimators from (\ref{HACE_1})--(\ref{HACE_2}). Average
these estimators across individuals and apply the attenuation correction $%
\omega _{g,m}^{-1}$ to obtain $\tilde{\Omega}_{\gamma ,g,m}$ and $\tilde{%
\Omega}_{v,g,m}$. Calculate $\hat{B}_{\theta }$ using (\ref{B_2_Est}) and
obtain $\hat{{}\theta}^{bc}=\hat{{}\theta}-\hat{B}_{\theta }$.

\item \textbf{Estimate the asymptotic variance.} Construct the estimated
orthogonalized scores $\hat{U}_{i,t}$ and compute $\tilde{\Omega}_{u,n,T}$
using the regularized centering, Bartlett weights, bandwidth $k_{n,T}$, and
attenuation correction $\omega _{n,T}^{-1}$ defined in the inference
subsection. For numerical implementation, eigenvalues of $\tilde{\Omega}%
_{u,n,T}$ below $(nT)^{-1}$ may be replaced by $(nT)^{-1}$ before forming
the covariance estimator. Under the stated assumptions, this adjustment is
inactive with probability approaching one.

\item \textbf{Conduct inference.} Estimate the covariance matrix of $\hat{%
{}\theta}^{bc}$ by 
\begin{equation*}
\widehat{\mathrm{Avar}}(\hat{{}\theta}^{bc})=(nT)^{-1}\hat{H}_{\theta \theta
}^{-1}\tilde{\Omega}_{u,n,T}\hat{H}_{\theta \theta }^{-1}.
\end{equation*}%
Use the corresponding standard errors to construct Wald confidence intervals
and conduct hypothesis tests.
\end{enumerate}

All steps use the full sample without requiring classification of groups
into $\mathcal{V}_{0}$ and $\mathcal{V}_{1}$.

\section{Proofs of the Main Results\label{sec:AP2}}

\noindent \textsc{Proof of Theorem \ref{Rep_Theta}.} By (\ref{L3A-1}) in
Lemma \ref{L3A}, together with Assumptions \ref{A3} and \ref{A5}(i), we
obtain 
\begin{equation}
\max_{(g,m)\in \mathcal{V}_{1}}\left \vert (n_{g}T_{m})^{-1}\sum_{i\in
I_{g}}\sum_{t\in I_{m}}\left. \frac{\partial ^{|\nu |}\psi (z_{i,t};\phi )}{
\partial \phi _{1}^{\nu _{1}}\cdots \partial \phi _{k}^{\nu _{k}}}\right
\vert _{\phi =\tilde{{}\phi}_{g,m}}\right \vert =O_{p}(1),
\label{P_Rep_Theta_1}
\end{equation}%
for $|\nu |\leq 4$, where $\tilde{{}\phi}_{g,m}$ lies between $\hat{{}\phi}%
_{g,m} $ and $\phi _{g,m}^{\ast }$ and may depend on $\nu $.

Let $\psi _{\theta }(z_{i,t};\phi )\equiv \partial \psi (z_{i,t};\phi
)/\partial \theta $ and $\psi _{\gamma }(z_{i,t};\phi )\equiv \partial \psi
(z_{i,t};\phi )/\partial \gamma $. Since $\theta ^{\ast }$ is an interior
point of $\Phi _{\theta }$, Lemma \ref{Consistency} implies that $\hat{{}\theta%
}$ is also interior with probability approaching one. Consequently, the
first-order condition for $\hat{{}\theta}$ holds over all groups, including
those in $\mathcal{V}_{0}$: 
\begin{equation}
\sum_{g\in \mathcal{G}}\sum_{m\in \mathcal{M}}\sum_{i\in I_{g}}\sum_{t\in
I_{m}}\psi _{\theta }(z_{i,t};\hat{{}\phi}_{g,m})=0_{d_{\theta }\times 1}.
\label{Foc_theta0}
\end{equation}%
Although Lemma \ref{Consistency} does not establish consistency of $\hat{%
{}\gamma}_{g,m}$ for $(g,m)\in \mathcal{V}_{0}$, such consistency is not
needed here. By Assumption \ref{A5}(i), the total number of observations in $%
\mathcal{V}_{0}$ is bounded by $K|\mathcal{V}_{0}|=o((nT)^{1/2})$. Together
with the uniform moment conditions in Assumption \ref{A3}, this implies that
the contribution of these groups to the first-order condition is $%
o_{p}((nT)^{1/2})$, as established in Lemma \ref{AU_1}(i). Subtracting this
contribution from the full-sample first-order condition (\ref{Foc_theta0})
and dividing by $nT$ yield 
\begin{equation}
(nT)^{-1}\sum_{(g,m)\in \mathcal{V}_{1}}\sum_{i\in I_{g}}\sum_{t\in
I_{m}}\psi _{\theta }(z_{i,t};\hat{{}\phi}_{g,m})=o_{p}((nT)^{-1/2}).
\label{Foc_theta}
\end{equation}%
A second-order Taylor expansion of the left-hand side of (\ref{Foc_theta})
around the pseudo-true parameter values yields 
\begin{align}
o_{p}((nT)^{-1/2})& =(nT)^{-1}\sum_{(g,m)\in \mathcal{V}_{1}}(n_{g}T_{m})[%
\hat{\Psi}_{\theta ,g,m}+\hat{\Psi}_{\theta \theta ,g,m}(\hat{{}\theta}-\theta
^{\ast })+\hat{\Psi}_{\theta \gamma ,g,m}(\hat{{}\gamma}_{g,m}-\gamma
_{g,m}^{\ast })]  \notag \\
& \text{ \ }+(2nT)^{-1}\left( \sum_{(g,m)\in \mathcal{V}_{1}}(n_{g}T_{m})(%
\hat{{}\phi}_{g,m}-\phi _{g,m}^{\ast })^{\top }\hat{\Psi}_{\theta _{j}\phi
\phi ,g,m}(\hat{{}\phi}_{g,m}-\phi _{g,m}^{\ast })\right) _{j=1,\ldots
,d_{\theta }}  \notag \\
& \text{ \ }+O_{p}\left( (nT)^{-1}\sum_{(g,m)\in \mathcal{V}%
_{1}}(n_{g}T_{m})\Vert \hat{{}\phi}_{g,m}-\phi _{g,m}^{\ast }\Vert ^{3}\right)
,  \label{P_Rep_Theta_2}
\end{align}%
where the remainder bound follows from Taylor's theorem and (\ref%
{P_Rep_Theta_1}).

By (\ref{Rate_gamma_1}) in Lemma \ref{Rate_gamma} and Lemma \ref{AU_1}(ii),%
\begin{eqnarray}
\sum_{(g,m)\in \mathcal{V}_{1}}(n_{g}T_{m})\Vert \hat{{}\gamma}_{g,m}-\gamma
_{g,m}^{\ast }\Vert ^{3} &\leq &\max_{(g,m)\in \mathcal{V}_{1}}\Vert \hat{%
{}\gamma}_{g,m}-\gamma _{g,m}^{\ast }\Vert \sum_{(g,m)\in \mathcal{V}%
_{1}}(n_{g}T_{m})\Vert \hat{{}\gamma}_{g,m}-\gamma _{g,m}^{\ast }\Vert ^{2} 
\notag \\
&=&O_{p}\left( |\mathcal{V}_{1}|^{1+1/p}\max_{(g,m)\in \mathcal{V}%
_{1}}(n_{g}T_{m})^{-1/2}\right) ,  \label{P_Rep_Theta_3}
\end{eqnarray}%
which, together with Assumption \ref{A5} and Lemma \ref{Rate_theta}, yields%
\begin{eqnarray}
\sum_{(g,m)\in \mathcal{V}_{1}}(n_{g}T_{m})\Vert \hat{{}\phi}_{g,m}-\phi
_{g,m}^{\ast }\Vert ^{3} &\leq &K\sum_{(g,m)\in \mathcal{V}%
_{1}}(n_{g}T_{m})\Vert \hat{{}\gamma}_{g,m}-\gamma _{g,m}^{\ast }\Vert
^{3}+K(nT)\Vert \hat{{}\theta}-\theta ^{\ast }\Vert ^{3}  \notag \\
&=&O_{p}\left( |\mathcal{V}_{1}|^{1+1/p}\max_{(g,m)\in \mathcal{V}%
_{1}}(n_{g}T_{m})^{-1/2}\right) =o_{p}((nT)^{1/2}).  \label{P_Rep_Theta_4}
\end{eqnarray}

By (\ref{L3A-1}) in Lemma \ref{L3A} and Assumption \ref{A5}(i), the sample
second derivatives converge uniformly over $\mathcal{V}_{1}$: 
\begin{equation*}
\max_{(g,m)\in \mathcal{V}_{1}}\left \Vert \hat{\Psi}_{\theta \theta
,g,m}-\Psi _{\theta \theta ,g,m}\right \Vert =O_{p}\left( |\mathcal{V}%
_{1}|^{1/p}\max_{(g,m)\in \mathcal{V}_{1}}(n_{g}T_{m})^{-1/2}\right)
=o_{p}(1).
\end{equation*}%
Together with Lemma \ref{Rate_theta}, this implies 
\begin{equation}
\sum_{(g,m)\in \mathcal{V}_{1}}(n_{g}T_{m})\hat{\Psi}_{\theta \theta ,g,m}(%
\hat{{}\theta}-\theta ^{\ast })=\sum_{(g,m)\in \mathcal{V}_{1}}(n_{g}T_{m})%
\Psi _{\theta \theta ,g,m}(\hat{{}\theta}-\theta ^{\ast })+o_{p}((nT)^{1/2}).
\label{P_Rep_Theta_5}
\end{equation}

Substituting the expansions in Lemmas \ref{Rep_Theta_1} and \ref{Rep_Theta_2}
into (\ref{P_Rep_Theta_2}), using (\ref{P_Rep_Theta_4}) and (\ref%
{P_Rep_Theta_5}), as well as the definitions of $B_{\theta ,g,m}$ and $%
H_{\theta \theta }$, we have%
\begin{eqnarray}
o_{p}((nT)^{-1/2}) &=&(nT)^{-1}\sum_{(g,m)\in \mathcal{V}_{1}}(n_{g}T_{m})(%
\hat{\Psi}_{\theta ,g,m}-\Psi _{\theta \gamma ,g,m}\Psi _{\gamma \gamma
,g,m}^{-1}\hat{\Psi}_{\gamma ,g,m})  \notag \\
&&-H_{\theta \theta }(\hat{{}\theta}-\theta ^{\ast })+(nT)^{-1}\sum_{(g,m)\in 
\mathcal{V}_{1}}(n_{g}T_{m})B_{\theta ,g,m}.  \label{P_Rep_Theta_9}
\end{eqnarray}%
Finally, Assumption \ref{A4} gives $\Vert H_{\theta \theta }^{-1}\Vert =O(1)$%
. Multiplying (\ref{P_Rep_Theta_9}) by $H_{\theta \theta }^{-1}$ and
rearranging yields (\ref{Theta_Exp}).\hfill $Q.E.D.$

\bigskip

\noindent \textsc{Proof of Theorem \ref{Asy_Dnt_Theta}.} Combining Theorem %
\ref{Rep_Theta}, Assumption \ref{A4}, and (\ref{Def_U_it}) yields%
\begin{equation}
(nT)^{1/2}(\hat{{}\theta}-\theta ^{\ast }-B_{\theta })=H_{\theta \theta
}^{-1}n^{-1/2}\sum_{i\leq n}S_{i,T}+o_{p}(1).  \label{P_Asy_Dnt_Theta_0b}
\end{equation}%
The uniform moment and geometric mixing bounds in Assumptions \ref{A1} and %
\ref{A3}, the curvature condition in Assumption \ref{A4}, and the
nondegeneracy condition in Assumption \ref{A6} imply that%
\begin{equation}
\left \Vert H_{\theta \theta }^{-1}\right \Vert +\left \Vert H_{\theta
\theta }\right \Vert +\left \Vert \Omega _{u,n,T}\right \Vert +\left \Vert
\Omega _{u,n,T}^{-1}\right \Vert \leq K.  \label{P_Asy_Dnt_Theta_0}
\end{equation}%
Together with (\ref{P_Asy_Dnt_Theta_0b}), this gives 
\begin{eqnarray}
&&(H_{\theta \theta }^{-1}\Omega _{u,n,T}H_{\theta \theta
}^{-1})^{-1/2}(nT)^{1/2}(\hat{{}\theta}-\theta ^{\ast }-B_{\theta })  \notag \\
&=&(H_{\theta \theta }^{-1}\Omega _{u,n,T}H_{\theta \theta
}^{-1})^{-1/2}H_{\theta \theta }^{-1}n^{-1/2}\sum_{i\leq n}S_{i,T}+o_{p}(1).
\label{P_Asy_Dnt_Theta_1}
\end{eqnarray}%
It therefore suffices to establish the scalar central limit theorem%
\begin{equation}
n^{-1/2}\sum_{i\leq n}S_{i,T}(\ell )\rightarrow _{d}N(0,1),
\label{P_Asy_Dnt_Theta_2}
\end{equation}%
where $S_{i,T}(\ell )\equiv \ell ^{\top }\Omega _{u,n,T}^{-1/2}S_{i,T}$, for
any nonrandom vector $\ell \in \mathbb{R}^{d_{\theta }}$ with $\ell ^{\top
}\ell =1$. To see why this suffices, define $Q_{n,T}\equiv (H_{\theta \theta
}^{-1}\Omega _{u,n,T}H_{\theta \theta }^{-1})^{-1/2}H_{\theta \theta
}^{-1}\Omega _{u,n,T}^{1/2}$. Then $Q_{n,T}Q_{n,T}^{\top }=I_{d_{\theta }}$.
Hence, 
\begin{equation*}
(H_{\theta \theta }^{-1}\Omega _{u,n,T}H_{\theta \theta
}^{-1})^{-1/2}H_{\theta \theta }^{-1}n^{-1/2}\sum_{i\leq
n}S_{i,T}=Q_{n,T}\Omega _{u,n,T}^{-1/2}n^{-1/2}\sum_{i\leq n}S_{i,T}.
\end{equation*}%
The matrix $Q_{n,T}$ is nonrandom and orthogonal. Although it need not
converge, the compactness of the orthogonal group and the subsequence
principle show that (\ref{P_Asy_Dnt_Theta_2}), together with (\ref%
{P_Asy_Dnt_Theta_1}) and Slutsky's theorem, implies (\ref{Asy_Dnt_Theta_1}).

By the subsequence principle, it suffices to consider two cases: (i) $%
n\rightarrow \infty $; and (ii) $n\leq K$ and $T\rightarrow \infty $. We
first consider case (i). The population first-order conditions defining $%
\phi _{\mathcal{V}_{1}}^{\ast }$, as well as the definition of $U_{i,t}$ for 
$i\in I_{g}$ and $t\in I_{m}$ with $(g,m)\in \mathcal{V}_{0}$, imply that $%
\sum_{i\leq n}\sum_{t\leq T}\mathbb{E}[U_{i,t}]=0_{d_{\theta }}$.
Consequently, 
\begin{equation*}
n^{-1/2}\sum_{i\leq n}S_{i,T}(\ell )=(nT)^{-1/2}\ell ^{\top }\Omega
_{u,n,T}^{-1/2}\sum_{i\leq n}\sum_{t\leq T}U_{i,t}=(nT)^{-1/2}\ell ^{\top
}\Omega _{u,n,T}^{-1/2}\sum_{i\leq n}\sum_{t\leq T}\left( U_{i,t}-\mathbb{E}%
[U_{i,t}]\right) .
\end{equation*}%
Subtracting the population means does not change the covariance matrices or
the strong-mixing coefficients. Moreover, the population first-order
conditions ensure that the sum of the population means over $i$ and $t$ is
zero, so centering leaves the aggregate score unchanged. Thus, without loss
of generality, we replace $U_{i,t}$ by $U_{i,t}-\mathbb{E}[U_{i,t}]$ and
continue to denote the centered variable by $U_{i,t}$ in both cases. In
particular, 
\begin{equation}
\mathbb{E}[S_{i,T}(\ell )]=0.  \label{P_Asy_Dnt_Theta_3}
\end{equation}%
Assumption \ref{A1}(ii) ensures that $S_{i,T}(\ell )$ is independent across $%
i$. Consequently,%
\begin{eqnarray}
\mathrm{Var}\left( n^{-1/2}\sum_{i\leq n}S_{i,T}(\ell )\right)
&=&n^{-1}\sum_{i\leq n}\mathrm{Var}\left( S_{i,T}(\ell )\right)  \notag \\
&=&\ell ^{\top }\Omega _{u,n,T}^{-1/2}\left( n^{-1}\sum_{i\leq n}\Omega
_{u,i,T}\right) \Omega _{u,n,T}^{-1/2}\ell =1.  \label{P_Asy_Dnt_Theta_4}
\end{eqnarray}%
For $i\in I_{g}$ and $t\in I_{m}$ with $(g,m)\in \mathcal{V}_{1}$, Jensen's
inequality, the $c_{r}$-inequality, the Cauchy--Schwarz inequality, and
Assumptions \ref{A3} and \ref{A4} imply that%
\begin{eqnarray}
\mathbb{E}\left[ \Vert U_{i,t}\Vert ^{4}\right] &\leq &K\mathbb{E}\left[
\Vert \psi _{\theta }(z_{i,t})-\Psi _{\theta \gamma ,g,m}\Psi _{\gamma
\gamma ,g,m}^{-1}\psi _{\gamma }(z_{i,t})\Vert ^{4}\right]  \notag \\
&\leq &K\mathbb{E}\left[ \Vert \psi _{\theta }(z_{i,t})\Vert ^{4}+\Vert \Psi
_{\theta \gamma ,g,m}\Vert ^{4}\Vert \Psi _{\gamma \gamma ,g,m}^{-1}\Vert
^{4}\Vert \psi _{\gamma }(z_{i,t})\Vert ^{4}\right] \leq K.
\label{P_Asy_Dnt_Theta_4b}
\end{eqnarray}%
Since $U_{i,t}=0$ for $(g,m)\in \mathcal{V}_{0}$, we have $\sup_{i\leq
n,t\leq T}\mathbb{E}[\Vert U_{i,t}\Vert ^{4}]\leq K$. Since $|\ell ^{\top
}\Omega _{u,n,T}^{-1/2}U_{i,t}|\leq (\ell ^{\top }\Omega _{u,n,T}^{-1}\ell
)^{1/2}\left \Vert U_{i,t}\right \Vert $ by the Cauchy--Schwarz inequality,
from Assumption \ref{A6} and (\ref{P_Asy_Dnt_Theta_4b}), it follows that 
\begin{equation}
\mathbb{E}\left[ |\ell ^{\top }\Omega _{u,n,T}^{-1/2}U_{i,t}|^{2+2\delta
^{\prime }}\right] \leq (\ell ^{\top }\Omega _{u,n,T}^{-1}\ell )^{1+\delta
^{\prime }}\mathbb{E}[\left \Vert U_{i,t}\right \Vert ^{2+2\delta ^{\prime
}}]\leq K,  \label{P_Asy_Dnt_Theta_5}
\end{equation}%
for any $\delta ^{\prime }\in (0,1/2)$. The last inequality follows because $%
\ell ^{\top }\Omega _{u,n,T}^{-1}\ell \leq K$ under Assumption \ref{A6},
while (\ref{P_Asy_Dnt_Theta_4b}) and Jensen's inequality imply that $\mathbb{%
E}[\Vert U_{i,t}\Vert ^{2+2\delta ^{\prime }}]\leq K$. Applying Rosenthal's
inequality for strongly mixing processes (see Theorem 2 in Section 1.4 of 
\cite{doukhan1994mixing}, with $\tau =2+\delta ^{\prime }$ and $\varepsilon
=\delta ^{\prime }$), and using the uniform geometric mixing bound in
Assumption \ref{A1}(iii), we obtain, for any $\delta ^{\prime }\in (0,1/2)$,%
\begin{equation*}
\mathbb{E}\left[ |S_{i,T}(\ell )|^{2+\delta ^{\prime }}\right] \leq K\max
\left \{ \left( \sum_{t\leq T}||T^{-1/2}\ell ^{\top }\Omega
_{u,n,T}^{-1/2}U_{i,t}||_{2+\delta ^{\prime }}^{2}\right) ^{\frac{2+\delta
^{\prime }}{2}},\sum_{t\leq T}||T^{-1/2}\ell ^{\top }\Omega
_{u,n,T}^{-1/2}U_{i,t}||_{2+2\delta ^{\prime }}^{2+\delta ^{\prime }}\right
\} .
\end{equation*}%
Applying (\ref{P_Asy_Dnt_Theta_5}) to the terms on the right-hand side
yields $\max_{i\leq n}\mathbb{E}\left[ |S_{i,T}(\ell )|^{2+\delta ^{\prime }}%
\right] \leq K$. It follows that%
\begin{equation}
n^{-(2+\delta ^{\prime })/2}\sum_{i\leq n}\mathbb{E}\left[ |S_{i,T}(\ell
)|^{2+\delta ^{\prime }}\right] \leq Kn^{-\delta ^{\prime }/2}\rightarrow 0.
\label{P_Asy_Dnt_Theta_6}
\end{equation}%
Since\ $S_{i,T}(\ell )$ is independent across $i$, and (\ref%
{P_Asy_Dnt_Theta_3})--(\ref{P_Asy_Dnt_Theta_6})\ verify the moment and
variance conditions, the Lyapunov central limit theorem gives $%
n^{-1/2}\sum_{i\leq n}S_{i,T}(\ell )\rightarrow _{d}N(0,1)$. This
establishes (\ref{P_Asy_Dnt_Theta_2}) in case (i).

We now consider case (ii), where $n\leq K$ and $T\rightarrow \infty $. Let $%
Y_{n,T,t}\equiv n^{-1/2}\sum_{i\leq n}\ell ^{\top }\Omega
_{u,n,T}^{-1/2}U_{i,t}$, where $U_{i,t}$ is centered as above. We apply
Theorem 1 in \cite{ekstrom2014general} to the triangular array $%
\{Y_{n,T,t}\}_{t\leq T}$. Under Assumption \ref{A1}, Theorem 5.2(a) of \cite%
{bradley2005basic} implies that the array is strongly mixing with mixing
coefficients satisfying%
\begin{equation}
\alpha _{n,T}(j)\leq \sum_{i\leq n}\alpha _{i}(j)\leq n\max_{i\leq n}\alpha
_{i}(j)\leq Ka^{j},  \label{P_Asy_Dnt_Theta_7}
\end{equation}%
uniformly over $n$ and $T$, since $n$ is bounded. By Jensen's inequality,
the Cauchy--Schwarz inequality, Assumption \ref{A6}, and (\ref%
{P_Asy_Dnt_Theta_4b}), 
\begin{equation}
\mathbb{E}[|Y_{n,T,t}|^{4}]\leq n\sum_{i\leq n}\mathbb{E}\left[ |\ell ^{\top
}\Omega _{u,n,T}^{-1/2}U_{i,t}|^{4}\right] \leq n(\ell ^{\top }\Omega
_{u,n,T}^{-1}\ell )^{2}\sum_{i\leq n}\mathbb{E}[\Vert U_{i,t}\Vert ^{4}]\leq
K,  \label{P_Asy_Dnt_Theta_8}
\end{equation}%
uniformly over $n$, $T$, and $t$. This verifies condition (B1) of Theorem 1
in \cite{ekstrom2014general}. Condition (B3) follows from the uniform
geometric mixing bound in (\ref{P_Asy_Dnt_Theta_7}), since $%
\sum_{j=0}^{\infty }(j+1)^{2}\alpha _{n,T}(j)^{1/3}\leq K$. Moreover, by (%
\ref{P_Asy_Dnt_Theta_4}), $\mathrm{Var}(T^{-1/2}\sum_{t\leq T}Y_{n,T,t})=1$.
Therefore, Theorem 1 of \cite{ekstrom2014general} implies (\ref%
{P_Asy_Dnt_Theta_2}) in case (ii), completing the proof. \hfill $Q.E.D.$

\bigskip

\noindent \textsc{Proof of Lemma \ref{Bias_Est_Cons}.} Let $\hat{C}_{\theta
,g,m}\equiv \hat{A}_{g,m}\tilde{\Omega}_{\gamma ,g,m}-\bar{\Psi}_{\gamma
\gamma ,g,m}^{-1}\tilde{\Omega}_{v,g,m}$ for any $(g,m)\in \mathcal{G}\times 
\mathcal{M}$ and $C_{\theta ,g,m}\equiv A_{g,m}\Omega _{\gamma ,g,m}-\Psi
_{\gamma \gamma ,g,m}^{-1}\Omega _{v,g,m}$ for any $(g,m)\in \mathcal{V}_{1}$%
. Under Assumptions \ref{A3} and \ref{A4}, we have%
\begin{equation}
\max_{(g,m)\in \mathcal{V}_{1}}||A_{g,m}||\leq \max_{(g,m)\in \mathcal{V}%
_{1}}\frac{||\Psi _{\theta \gamma \gamma ,g,m}||}{2||\Psi _{\gamma \gamma
,g,m}||^{2}}+\max_{(g,m)\in \mathcal{V}_{1}}\frac{||\Psi _{\theta \gamma
,g,m}||\times ||\Psi _{\gamma \gamma \gamma ,g,m}||}{2||\Psi _{\gamma \gamma
,g,m}||^{3}}\leq K.  \label{P_Bias_Est_Cons_0a}
\end{equation}%
By the definition of $\bar{\Psi}_{\gamma \gamma ,g,m}$ and Assumption \ref%
{A5}(i),\ for every $(g,m)\in \mathcal{V}_{0}$, 
\begin{equation}
|\bar{\Psi}_{\gamma \gamma ,g,m}|=|\tilde{\Psi}_{\gamma \gamma
,g,m}|+(n_{g}T_{m})^{-2}\geq (n_{g}T_{m})^{-2}\geq K^{-1}.
\label{P_Bias_Est_Cons_0c}
\end{equation}%
Consequently, by the definition of $\hat{A}_{g,m}$, (\ref{P_Bias_Est_Cons_0c}%
), and the Cauchy--Schwarz inequality,%
\begin{eqnarray}
\sum_{(g,m)\in \mathcal{V}_{0}}\Vert \hat{A}_{g,m}\Vert ^{2} &\leq
&K\sum_{(g,m)\in \mathcal{V}_{0}}\left( \Vert \tilde{\Psi}_{\theta \gamma
\gamma ,g,m}\Vert ^{2}+\Vert \tilde{\Psi}_{\theta \gamma ,g,m}\Vert ^{2}|%
\tilde{\Psi}_{\gamma \gamma \gamma ,g,m}|^{2}\right)  \notag \\
&\leq &K\left( \sum_{(g,m)\in \mathcal{V}_{0}}\Vert \tilde{\Psi}_{\theta
\gamma ,g,m}\Vert ^{4}\right) ^{1/2}\left( \sum_{(g,m)\in \mathcal{V}_{0}}|%
\tilde{\Psi}_{\gamma \gamma \gamma ,g,m}|^{4}\right) ^{1/2}  \notag \\
&&+K|\mathcal{V}_{0}|^{1/2}\left( \sum_{(g,m)\in \mathcal{V}_{0}}\Vert 
\tilde{\Psi}_{\theta \gamma \gamma ,g,m}\Vert ^{4}\right) ^{1/2}\overset{}{=}%
O_{p}(|\mathcal{V}_{0}|),  \label{P_Bias_Est_Cons_0d}
\end{eqnarray}%
where the last equality follows from Lemma \ref{AU_1}(iii). Combining (\ref%
{P_Bias_Est_Cons_0c}), (\ref{P_Bias_Est_Cons_0d}), and Lemma \ref{AU_1}(iv),
and applying the Cauchy--Schwarz inequality, we obtain%
\begin{eqnarray}
\sum_{(g,m)\in \mathcal{V}_{0}}\Vert \hat{C}_{\theta ,g,m}\Vert &\leq
&\sum_{(g,m)\in \mathcal{V}_{0}}\left( \Vert \hat{A}_{g,m}\Vert \Vert \tilde{%
\Omega}_{\gamma ,g,m}\Vert +|\bar{\Psi}_{\gamma \gamma ,g,m}^{-1}|\Vert 
\tilde{\Omega}_{v,g,m}\Vert \right)  \notag \\
&\leq &\left( \sum_{(g,m)\in \mathcal{V}_{0}}\Vert \hat{A}_{g,m}\Vert
^{2}\right) ^{1/2}\left( \sum_{(g,m)\in \mathcal{V}_{0}}||\tilde{\Omega}%
_{\gamma ,g,m}||^{2}\right) ^{1/2}  \notag \\
&&+K\sum_{(g,m)\in \mathcal{V}_{0}}\Vert \tilde{\Omega}_{v,g,m}\Vert \overset%
{}{=}O_{p}(|\mathcal{V}_{0}|)=o_{p}((nT)^{1/2}),  \label{P_Bias_Est_Cons_0e}
\end{eqnarray}%
where the last equality holds by Assumption \ref{A5}(i). Dividing (\ref%
{P_Bias_Est_Cons_0e}) by $nT$ yields 
\begin{equation}
(nT)^{-1}\sum_{(g,m)\in \mathcal{V}_{0}}||\hat{C}_{\theta
,g,m}||=o_{p}((nT)^{-1/2}).  \label{P_Bias_Est_Cons_0}
\end{equation}

From the triangle inequality, it follows that%
\begin{eqnarray}
\left \Vert \sum_{(g,m)\in \mathcal{V}_{1}}(\hat{C}_{\theta ,g,m}-C_{\theta
,g,m})\right \Vert &\leq &\sum_{(g,m)\in \mathcal{V}_{1}}\left \Vert \hat{A}%
_{g,m}\tilde{\Omega}_{\gamma ,g,m}-A_{g,m}\Omega _{\gamma ,g,m}\right \Vert 
\notag \\
&&+\sum_{(g,m)\in \mathcal{V}_{1}}\left \Vert \bar{\Psi}_{\gamma \gamma
,g,m}^{-1}\tilde{\Omega}_{v,g,m}-\Psi _{\gamma \gamma ,g,m}^{-1}\Omega
_{v,g,m}\right \Vert .  \label{P_Bias_Est_Cons_1}
\end{eqnarray}%
For the first term on the right-hand side of (\ref{P_Bias_Est_Cons_1}), the
triangle inequality and the Cauchy--Schwarz inequality yield%
\begin{eqnarray}
\sum_{(g,m)\in \mathcal{V}_{1}}||\hat{A}_{g,m}\tilde{\Omega}_{\gamma
,g,m}-A_{g,m}\Omega _{\gamma ,g,m}|| &\leq &\max_{(g,m)\in \mathcal{V}_{1}}||%
\hat{A}_{g,m}-A_{g,m}||\sum_{(g,m)\in \mathcal{V}_{1}}||\tilde{\Omega}%
_{\gamma ,g,m}-\Omega _{\gamma ,g,m}||  \notag \\
&&+\max_{(g,m)\in \mathcal{V}_{1}}||A_{g,m}||\sum_{(g,m)\in \mathcal{V}%
_{1}}||\tilde{\Omega}_{\gamma ,g,m}-\Omega _{\gamma ,g,m}||  \notag \\
&&+\max_{(g,m)\in \mathcal{V}_{1}}||\Omega _{\gamma ,g,m}||\sum_{(g,m)\in 
\mathcal{V}_{1}}||\hat{A}_{g,m}-A_{g,m}||.  \label{P_Bias_Est_Cons_2}
\end{eqnarray}%
By Assumption \ref{A5}(i), Lemmas \ref{AU_1}(v) and \ref{AU_2}, we have%
\begin{eqnarray}
&&\max_{(g,m)\in \mathcal{V}_{1}}||\hat{A}_{g,m}-A_{g,m}||(nT)^{-1}%
\sum_{(g,m)\in \mathcal{V}_{1}}||\tilde{\Omega}_{\gamma ,g,m}-\Omega
_{\gamma ,g,m}||  \notag \\
&\leq &|\mathcal{V}_{1}|^{1/p}\max_{(g,m)\in \mathcal{V}%
_{1}}(n_{g}T_{m})^{-1/2}\max_{(g,m)\in \mathcal{V}_{1}}|\mathcal{V}%
_{1}|^{-1/p}(n_{g}T_{m})^{1/2}||\hat{A}_{g,m}-A_{g,m}||  \notag \\
&&\times (nT)^{-1}\sum_{(g,m)\in \mathcal{V}_{1}}||\tilde{\Omega}_{\gamma
,g,m}-\Omega _{\gamma ,g,m}||\overset{}{=}o_{p}\left( (nT)^{-1/2}\right) .
\label{P_Bias_Est_Cons_3}
\end{eqnarray}%
Lemma \ref{AU_2} and (\ref{P_Bias_Est_Cons_0a}) imply that 
\begin{equation}
\max_{(g,m)\in \mathcal{V}_{1}}||A_{g,m}||(nT)^{-1}\sum_{(g,m)\in \mathcal{V}%
_{1}}||\tilde{\Omega}_{\gamma ,g,m}-\Omega _{\gamma ,g,m}||=o_{p}\left(
(nT)^{-1/2}\right) .  \label{P_Bias_Est_Cons_5}
\end{equation}%
From Assumption \ref{A5}, Lemma \ref{AU_1}(v)\ and Lemma \ref{AU_2}, it
follows that 
\begin{eqnarray}
&&\max_{(g,m)\in \mathcal{V}_{1}}||\Omega _{\gamma
,g,m}||(nT)^{-1}\sum_{(g,m)\in \mathcal{V}_{1}}||\hat{A}_{g,m}-A_{g,m}|| 
\notag \\
&\leq &K\frac{|\mathcal{V}_{1}|^{1+1/p}}{nT}\max_{(g,m)\in \mathcal{V}%
_{1}}(n_{g}T_{m})^{-1/2}\max_{(g,m)\in \mathcal{V}_{1}}\frac{||\hat{A}%
_{g,m}-A_{g,m}||}{|\mathcal{V}_{1}|^{1/p}(n_{g}T_{m})^{-1/2}}\overset{}{=}%
o_{p}\left( (nT)^{-1/2}\right) .  \label{P_Bias_Est_Cons_6}
\end{eqnarray}%
Combining (\ref{P_Bias_Est_Cons_2}), (\ref{P_Bias_Est_Cons_3}), (\ref%
{P_Bias_Est_Cons_5}) and (\ref{P_Bias_Est_Cons_6}) yields%
\begin{equation}
(nT)^{-1}\sum_{(g,m)\in \mathcal{V}_{1}}||\hat{A}_{g,m}\tilde{\Omega}%
_{\gamma ,g,m}-A_{g,m}\Omega _{\gamma ,g,m}||=o_{p}\left( (nT)^{-1/2}\right)
.  \label{P_Bias_Est_Cons_7}
\end{equation}

We next consider the second term on the right-hand side of (\ref%
{P_Bias_Est_Cons_1}). By the triangle inequality and the Cauchy--Schwarz
inequality, we obtain%
\begin{eqnarray}
&&\sum_{(g,m)\in \mathcal{V}_{1}}||\bar{\Psi}_{\gamma \gamma ,g,m}^{-1}%
\tilde{\Omega}_{v,g,m}-\Psi _{\gamma \gamma ,g,m}^{-1}\Omega _{v,g,m}|| 
\notag \\
&\leq &\max_{(g,m)\in \mathcal{V}_{1}}||\bar{\Psi}_{\gamma \gamma
,g,m}^{-1}-\Psi _{\gamma \gamma ,g,m}^{-1}||\sum_{(g,m)\in \mathcal{V}_{1}}||%
\tilde{\Omega}_{v,g,m}-\Omega _{v,g,m}||  \notag \\
&&+|\mathcal{V}_{1}|\max_{(g,m)\in \mathcal{V}_{1}}||\Omega
_{v,g,m}||\max_{(g,m)\in \mathcal{V}_{1}}||\bar{\Psi}_{\gamma \gamma
,g,m}^{-1}-\Psi _{\gamma \gamma ,g,m}^{-1}||  \notag \\
&&+\max_{(g,m)\in \mathcal{V}_{1}}||\Psi _{\gamma \gamma
,g,m}^{-1}||\sum_{(g,m)\in \mathcal{V}_{1}}||\tilde{\Omega}_{v,g,m}-\Omega
_{v,g,m}||.  \label{P_Bias_Est_Cons_8}
\end{eqnarray}%
Assumption \ref{A5}(i) and Lemma \ref{AU_1}(v) imply that 
\begin{equation*}
\max_{(g,m)\in \mathcal{V}_{1}}||\bar{\Psi}_{\gamma \gamma ,g,m}^{-1}-\Psi
_{\gamma \gamma ,g,m}^{-1}||=o_{p}(1).
\end{equation*}%
Therefore, the first term on the right-hand side of (\ref{P_Bias_Est_Cons_8}%
) is $o_{p}((nT)^{1/2})$ by Lemma \ref{AU_2}. The third term is also $%
o_{p}((nT)^{1/2})$ by Assumption \ref{A4} and Lemma \ref{AU_2}. Finally,
Lemmas \ref{AU_1}(v) and \ref{AU_2}, together with Assumption \ref{A5},
imply that the second term is 
\begin{equation*}
O_{p}\left( |\mathcal{V}_{1}|^{1+1/p}\max_{(g,m)\in \mathcal{V}%
_{1}}(n_{g}T_{m})^{-1/2}\right) =o_{p}((nT)^{1/2}).
\end{equation*}%
Consequently, 
\begin{equation}
(nT)^{-1}\sum_{(g,m)\in \mathcal{V}_{1}}||\bar{\Psi}_{\gamma \gamma
,g,m}^{-1}\tilde{\Omega}_{v,g,m}-\Psi _{\gamma \gamma ,g,m}^{-1}\Omega
_{v,g,m}||=o_{p}\left( (nT)^{-1/2}\right) .  \label{P_Bias_Est_Cons_9}
\end{equation}%
From (\ref{P_Bias_Est_Cons_1}), (\ref{P_Bias_Est_Cons_7}) and (\ref%
{P_Bias_Est_Cons_9}), we obtain%
\begin{equation*}
\left \Vert (nT)^{-1}\sum_{(g,m)\in \mathcal{V}_{1}}(\hat{C}_{\theta
,g,m}-C_{\theta ,g,m})\right \Vert =o_{p}\left( (nT)^{-1/2}\right) .
\end{equation*}%
Together with (\ref{P_Bias_Est_Cons_0}), this implies that%
\begin{equation}
\left \Vert (nT)^{-1}\sum_{g\in \mathcal{G}}\sum_{m\in \mathcal{M}}\hat{C}%
_{\theta ,g,m}-(nT)^{-1}\sum_{(g,m)\in \mathcal{V}_{1}}C_{\theta ,g,m}\right
\Vert =o_{p}\left( (nT)^{-1/2}\right) .  \label{P_Bias_Est_Cons_10}
\end{equation}

By Assumption \ref{A4} and Lemma \ref{Hessian_Cons}, 
\begin{equation*}
\Vert \hat{H}_{\theta \theta }^{-1}-H_{\theta \theta }^{-1}\Vert
=o_{p}(1),\qquad \Vert H_{\theta \theta }^{-1}\Vert =O(1).
\end{equation*}%
Moreover, Assumptions \ref{A3}, \ref{A4}, and \ref{A5}(ii), together with
Lemma \ref{AU_2}, imply that 
\begin{equation*}
(nT)^{-1}\sum_{(g,m)\in \mathcal{V}_{1}}C_{\theta
,g,m}=O(GM(nT)^{-1})=O((nT)^{-1/2}).
\end{equation*}%
Together with (\ref{P_Bias_Est_Cons_10}), this gives 
\begin{equation*}
(nT)^{-1}\sum_{g\in \mathcal{G}}\sum_{m\in \mathcal{M}}\hat{C}_{\theta
,g,m}=O_{p}((nT)^{-1/2}).
\end{equation*}%
Consequently, by the definitions of $\hat{B}_{\theta }$ and $B_{\theta }$
and the triangle inequality,%
\begin{eqnarray*}
\Vert \hat{B}_{\theta }-B_{\theta }\Vert &\leq &\Vert \hat{H}_{\theta \theta
}^{-1}-H_{\theta \theta }^{-1}\Vert \left \Vert (nT)^{-1}\sum_{g\in \mathcal{%
G}}\sum_{m\in \mathcal{M}}\hat{C}_{\theta ,g,m}\right \Vert \\
&&+\Vert H_{\theta \theta }^{-1}\Vert \left \Vert (nT)^{-1}\sum_{g\in 
\mathcal{G}}\sum_{m\in \mathcal{M}}\hat{C}_{\theta
,g,m}-(nT)^{-1}\sum_{(g,m)\in \mathcal{V}_{1}}C_{\theta ,g,m}\right \Vert 
\overset{}{=}o_{p}((nT)^{-1/2}),
\end{eqnarray*}%
where the last equality follows from the preceding bounds and (\ref%
{P_Bias_Est_Cons_10}). This proves the lemma.\hfill $Q.E.D.$

\bigskip

\noindent \textsc{Proof of Theorem \ref{Asy_Inference}.} By Assumption \ref%
{A4} and Lemma \ref{Hessian_Cons}, we have 
\begin{equation}
\hat{H}_{\theta \theta }^{-1}=H_{\theta \theta }^{-1}+o_{p}(1)=O_{p}(1).
\label{P_Asy_Inference_1}
\end{equation}%
Lemma \ref{HAC_Est} and (\ref{P_Asy_Dnt_Theta_0}) imply that 
\begin{equation}
\tilde{\Omega}_{u,n,T}=\Omega _{u,n,T}+o_{p}(1)=O_{p}(1).
\label{P_Asy_Inference_2}
\end{equation}

Consequently, the triangle inequality and the Cauchy--Schwarz inequality
give 
\begin{equation}
\hat{H}_{\theta \theta }^{-1}\tilde{\Omega}_{u,n,T}\hat{H}_{\theta \theta
}^{-1}-H_{\theta \theta }^{-1}\Omega _{u,n,T}H_{\theta \theta
}^{-1}=o_{p}(1).  \label{P_Asy_Inference_3}
\end{equation}%
Moreover, (\ref{P_Asy_Dnt_Theta_0}) and Assumption \ref{A6} imply that 
\begin{equation*}
\lambda _{\min }\left( H_{\theta \theta }^{-1}\Omega _{u,n,T}H_{\theta
\theta }^{-1}\right) \geq \Vert H_{\theta \theta }\Vert ^{-2}\lambda _{\min
}\left( \Omega _{u,n,T}\right) \geq K^{-1}.
\end{equation*}%
It follows from (\ref{P_Asy_Inference_3}) that, with probability approaching
one, the smallest eigenvalue of $\hat{H}_{\theta \theta }^{-1}\tilde{\Omega}%
_{u,n,T}\hat{H}_{\theta \theta }^{-1}$ is also uniformly bounded away from
zero. Since the inverse square-root map is uniformly continuous on the set
of symmetric positive definite matrices whose smallest eigenvalues are
bounded away from zero, we obtain 
\begin{equation}
(\hat{H}_{\theta \theta }^{-1}\tilde{\Omega}_{u,n,T}\hat{H}_{\theta \theta
}^{-1})^{-1/2}-\left( H_{\theta \theta }^{-1}\Omega _{u,n,T}H_{\theta \theta
}^{-1}\right) ^{-1/2}=o_{p}(1).  \label{P_Asy_Inference_4}
\end{equation}

Finally, Theorem \ref{Asy_Dnt_Theta} and (\ref{P_Asy_Dnt_Theta_0}) imply
that $(nT)^{1/2}(\hat{{}\theta}-\theta ^{\ast }-B_{\theta })=O_{p}(1)$. Since $%
(nT)^{1/2}(\hat{B}_{\theta }-B_{\theta })=o_{p}(1)$ by Lemma \ref%
{Bias_Est_Cons}, the desired result follows from (\ref{P_Asy_Inference_4}),
Theorem \ref{Asy_Dnt_Theta}, and Slutsky's theorem. \hfill $Q.E.D.$

\section{Auxiliary Lemmas \label{sec:AP3}}

This section presents the auxiliary lemmas used to establish the main
theoretical results in the preceding section. The proofs of these lemmas are
provided in the Online Appendix of the paper.

\begin{lemma}
\textit{\label{L3A}\ }Under Assumptions \ref{A1} and \ref{A3}, we have 
\begin{equation}
\max_{(g,m)\in \mathcal{V}_{1}}\sup_{\phi \in \Phi }\left \vert
(n_{g}T_{m})^{-1/2}\sum_{i\in I_{g}}\sum_{t\in I_{m}}\left( D^{\nu }\psi
\left( z_{i,t};\phi \right) -\mathbb{E}\left[ D^{\nu }\psi \left(
z_{i,t};\phi \right) \right] \right) \right \vert =O_{p}(|\mathcal{V}%
_{1}|^{1/p}),  \label{L3A-1}
\end{equation}%
for any multi-index $\nu \equiv (\nu _{1},\ldots ,\nu _{k})^{\top }$ of
nonnegative integers satisfying $|\nu |\equiv \sum_{j=1}^{k}\nu _{j}\leq 4$.
\end{lemma}

\begin{lemma}
\label{Consistency} Under\ Assumptions \ref{A1}, \ref{A2}, \ref{A3}, and \ref%
{A5}(i), we have 
\begin{equation*}
||\hat{{}\theta}-\theta ^{\ast }||+\max_{(g,m)\in \mathcal{V}_{1}}\left \Vert 
\hat{{}\gamma}_{g,m}-\gamma _{g,m}^{\ast }\right \Vert =o_{p}(1).
\end{equation*}
\end{lemma}

\begin{lemma}
\textit{\label{Rate_theta} }Under Assumptions \ref{A1}, \ref{A2}, \ref{A3}, %
\ref{A4}, and \ref{A5}, we have 
\begin{equation*}
\hat{{}\theta}-\theta ^{\ast }=O_{p}((nT)^{-1/2}+|\mathcal{V}%
_{1}|(nT)^{-1})=O_{p}((nT)^{-1/2}).
\end{equation*}
\end{lemma}

\begin{lemma}
\textit{\label{Rate_gamma} }Under Assumptions \ref{A1}, \ref{A2}, \ref{A3}, %
\ref{A4}, and \ref{A5}, we have 
\begin{equation}
\max_{(g,m)\in \mathcal{V}_{1}}|\mathcal{V}_{1}|^{-1/p}(n_{g}T_{m})^{1/2}||%
\hat{{}\gamma}_{g,m}-\gamma _{g,m}^{\ast }||=O_{p}(1),  \label{Rate_gamma_1}
\end{equation}%
and 
\begin{equation}
\max_{(g,m)\in \mathcal{V}_{1}}\frac{||\hat{{}\gamma}_{g,m}-\gamma
_{g,m}^{\ast }+\Psi _{\gamma \gamma ,g,m}^{-1}\hat{\Psi}_{\gamma ,g,m}+\Psi
_{\gamma \gamma ,g,m}^{-1}\Psi _{\gamma \theta ,g,m}(\hat{{}\theta}-\theta
^{\ast })||}{|\mathcal{V}_{1}|^{2/p}(n_{g}T_{m})^{-1}}=O_{p}(1).
\label{Rate_gamma_2}
\end{equation}
\end{lemma}

\begin{lemma}
\textit{\label{Rep_Theta_1} }Under Assumptions \ref{A1}, \ref{A2}, \ref{A3}, %
\ref{A4}, and \ref{A5}, we have%
\begin{align*}
& (nT)^{-1/2}\sum_{(g,m)\in \mathcal{V}_{1}}(n_{g}T_{m})(\hat{{}\phi}%
_{g,m}-\phi _{g,m}^{\ast })^{\top }\hat{\Psi}_{\theta _{j}\phi \phi ,g,m}(%
\hat{{}\phi}_{g,m}-\phi _{g,m}^{\ast }) \\
& =(nT)^{-1/2}\sum_{(g,m)\in \mathcal{V}_{1}}(n_{g}T_{m})\mathbb{E}[\hat{\Psi%
}_{\gamma ,g,m}^{\top }\Psi _{\gamma \gamma ,g,m}^{-1}\Psi _{\theta
_{j}\gamma \gamma ,g,m}\Psi _{\gamma \gamma ,g,m}^{-1}\hat{\Psi}_{\gamma
,g,m}]+o_{p}\left( 1\right) ,
\end{align*}%
where $\hat{\Psi}_{\theta _{j}\phi \phi ,g,m}\equiv
(n_{g}T_{m})^{-1}\sum_{i\in I_{g}}\sum_{t\in I_{m}}\left. \frac{\partial ^{2}%
}{\partial \phi \partial \phi ^{\top }}\left( \partial \psi (z_{i,t};\phi
)/\partial \theta _{j}\right) \right \vert _{\phi =\phi _{g,m}^{\ast }}$ for
any $j\leq d_{\theta }$.
\end{lemma}

\begin{lemma}
\textit{\label{Rep_Theta_2} }Under Assumptions \ref{A1}, \ref{A2}, \ref{A3}, %
\ref{A4} and \ref{A5}, we have%
\begin{align*}
& (nT)^{-1/2}\sum_{(g,m)\in \mathcal{V}_{1}}(n_{g}T_{m})\hat{\Psi}_{\theta
\gamma ,g,m}(\hat{{}\gamma}_{g,m}-\gamma _{g,m}^{\ast }) \\
& =-(nT)^{-1/2}\sum_{(g,m)\in \mathcal{V}_{1}}(n_{g}T_{m})[\Psi _{\theta
\gamma ,g,m}\Psi _{\gamma \gamma ,g,m}^{-1}\hat{\Psi}_{\gamma ,g,m}+\Psi
_{\theta \gamma ,g,m}\Psi _{\gamma \gamma ,g,m}^{-1}\Psi _{\gamma \theta
,g,m}(\hat{{}\theta}-\theta ^{\ast })] \\
& \text{ \  \ }-\frac{(nT)^{-1/2}}{2}\sum_{(g,m)\in \mathcal{V}%
_{1}}(n_{g}T_{m})\Psi _{\theta \gamma ,g,m}\Psi _{\gamma \gamma ,g,m}^{-1}(%
\mathbb{E}[\hat{\Psi}_{\gamma ,g,m}^{\top }\Psi _{\gamma \gamma
,g,m}^{-1}\Psi _{\gamma _{j}\gamma \gamma ,g,m}\Psi _{\gamma \gamma
,g,m}^{-1}\hat{\Psi}_{\gamma ,g,m}])_{j\leq d_{\gamma }} \\
& \text{ \  \ }-(nT)^{-1/2}\sum_{(g,m)\in \mathcal{V}_{1}}(n_{g}T_{m})\mathbb{%
E}[(\hat{\Psi}_{\theta \gamma ,g,m}-\Psi _{\theta \gamma ,g,m}\Psi _{\gamma
\gamma ,g,m}^{-1}\hat{\Psi}_{\gamma \gamma ,g,m})\Psi _{\gamma \gamma
,g,m}^{-1}\hat{\Psi}_{\gamma ,g,m}]+o_{p}(1),
\end{align*}%
where\ $\Psi _{\gamma _{j}\gamma \gamma ,g,m}\equiv
(n_{g}T_{m})^{-1}\sum_{i\in I_{g}}\sum_{t\in I_{m}}\mathbb{E}\left[ \left. 
\frac{\partial ^{2}}{\partial \gamma \partial \gamma ^{\top }}\left(
\partial \psi (z_{i,t};\phi )/\partial \gamma _{j}\right) \right \vert
_{\phi =\phi _{g,m}^{\ast }}\right] $ for any $j\leq d_{\gamma }$.
\end{lemma}

\begin{lemma}
\label{Hessian_Cons}\ Under Assumptions \ref{A1}, \ref{A2}, \ref{A3}, \ref%
{A4} and \ref{A5}, we have $\hat{H}_{\theta \theta }=H_{\theta \theta
}+o_{p}(1)$.
\end{lemma}

For any $(g,m)\in \mathcal{V}_{1}$ and $a\in \{ \theta \gamma ,\gamma \gamma
\}$, define%
\begin{equation*}
\tilde{\Omega}_{a,g,m}\equiv (n_{g}\omega _{g,m})^{-1}\sum_{i\in
I_{g}}\sum_{\left \vert j\right \vert \leq k_{g,m}}\left(
1-|j|(k_{g,m}+1)^{-1}\right) \tilde{\Gamma}_{a,i,m}(j),
\end{equation*}%
where $\tilde{\Gamma}_{a,i,m}(j)\equiv (T_{m}-\left \vert j\right \vert
)^{-1}\sum_{t\in \mathcal{T}_{j,m}}(\hat{{}\psi}_{a}(z_{i,t})-\tilde{{}\psi}%
_{a,i,m})(\hat{{}\psi}_{\gamma }(z_{i,t+j})-\tilde{{}\psi}_{\gamma ,i,m})$ and $%
\tilde{{}\psi}_{a,i,m}\equiv (T_{m}+\log (2n_{g}))^{-1}\sum_{t\in I_{m}}\hat{%
{}\psi}_{a}(z_{i,t})$. For any $(g,m)\in \mathcal{V}_{1}$ and $a\in \{ \gamma
,\theta \gamma ,\gamma \gamma \}$, let 
\begin{equation*}
\Omega _{a,g,m}\equiv n_{g}^{-1}\sum_{i\in I_{g}}\sum_{\left \vert j\right
\vert \leq T_{m}-1}\left( 1-|j|T_{m}^{-1}\right) \Gamma _{a,i,m}(j),
\end{equation*}%
where $\Gamma _{a,i,m}(j)\equiv (T_{m}-\left \vert j\right \vert
)^{-1}\sum_{t\in \mathcal{T}_{j,m}}\mathbb{E}[\psi _{a}^{\ast }(z_{i,t})\psi
_{\gamma }^{\ast }(z_{i,t+j})]$ and $\psi _{a}^{\ast }(z_{i,t})\equiv \psi
_{a}(z_{i,t})-\mathbb{E}[\psi _{a}(z_{i,t})]$.

\begin{lemma}
\textit{\label{AU_1} }Under Assumptions \ref{A1}, \ref{A2}, \ref{A3}, \ref%
{A4}, and \ref{A5},\ we have:

(i) $\sum_{(g,m)\in \mathcal{V}_{0}}\sum_{i\in I_{g}}\sum_{t\in I_{m}}\psi
_{\theta }(z_{i,t};\hat{{}\phi}_{g,m})=o_{p}((nT)^{1/2})$;

(ii) $\sum_{(g,m)\in \mathcal{V}_{1}}(n_{g}T_{m})\Vert \hat{{}\gamma}%
_{g,m}-\gamma _{g,m}^{\ast }\Vert ^{2}=O_{p}(|\mathcal{V}_{1}|)$;

(iii)\ $\sum_{(g,m)\in \mathcal{V}_{0}}(||\tilde{\Psi}_{ab,g,m}||^{4}+||%
\tilde{\Psi}_{a\gamma \gamma ,g,m}||^{4})=O_{p}(|\mathcal{V}_{0}|)$ for $%
a,b\in \{ \theta ,\gamma \}$;

(iv) $\sum_{(g,m)\in \mathcal{V}_{0}}(||\tilde{\Omega}_{\gamma ,g,m}||^{2}+||%
\tilde{\Omega}_{v,g,m}||)=O_{p}(|\mathcal{V}_{0}|)$;

(v) $\max_{(g,m)\in \mathcal{V}_{1}}|\mathcal{V}%
_{1}|^{-1/p}(n_{g}T_{m})^{1/2}(\Vert \bar{\Psi}_{\gamma \gamma
,g,m}^{-1}-\Psi _{\gamma \gamma ,g,m}^{-1}\Vert +\Vert \hat{A}%
_{g,m}-A_{g,m}\Vert )=O_{p}(1)$.
\end{lemma}

\begin{lemma}
\label{AU_2} Under Assumptions \ref{A1}, \ref{A2}, \ref{A3}, \ref{A4}, \ref%
{A5}, and \ref{A7}, for $a\in \{v,\gamma ,\theta \gamma ,\gamma \gamma \}$ ,
we have 
\begin{equation*}
(nT)^{-1}\sum_{(g,m)\in \mathcal{V}_{1}}||\tilde{\Omega}_{a,g,m}-\Omega
_{a,g,m}||=o_{p}\left( (nT)^{-1/2}\right) \  \  \  \text{and \ }\max_{(g,m)\in 
\mathcal{V}_{1}}||\Omega _{a,g,m}||\leq K.
\end{equation*}
\end{lemma}

\begin{lemma}
\label{HAC_Est}\ Under Assumptions \ref{A1}, \ref{A2}, \ref{A3}, \ref{A4}, %
\ref{A5}, and \ref{A8}, we have $\tilde{\Omega}_{u,n,T}-\Omega
_{u,n,T}=o_{p}(1)$.
\end{lemma}

\bigskip

{\small 
\ifx\undefined\BySame
\newcommand{\BySame}{\leavevmode\rule[.5ex]{3em}{.5pt}\ }
\fi
\ifx\undefined\textsc
\newcommand{\textsc}[1]{{\sc #1}}
\newcommand{\emph}[1]{{\em #1\/}}
\let\tmpsmall\small
\renewcommand{\small}{\tmpsmall\sc}
\fi

}

\end{document}